\documentclass[sigconf,screen]{acmart}
\AtBeginDocument{%
  }

\copyrightyear{2027}
\acmYear{2027}
\setcopyright{cc}
\setcctype{by}
\acmConference[KDD '27]{Proceedings of the 33rd ACM SIGKDD Conference on Knowledge Discovery and Data Mining V.1}{August 01--05, 2027}{San Jose, CA, USA}
\acmBooktitle{Proceedings of the 33rd ACM SIGKDD Conference on Knowledge Discovery and Data Mining V.1 (KDD '27), August 01--05, 2027, San Jose, CA, USA}
\acmDOI{10.1145/3862868.3871172}
\acmISBN{979-8-4007-3134-1/2027/08}
\usepackage{tikz}
\usepackage[most]{tcolorbox}
\usepackage{algorithm}
\usepackage{amsfonts}
\usepackage{amsmath}

\usepackage{amssymb}
\usepackage{amsthm}
\usepackage{bm}
\usepackage{comment}
\usepackage{caption}
\usepackage{framed}
\usepackage{mdframed}
\usepackage{listings}
\usepackage{makecell}

\usepackage{multirow}
\usepackage{booktabs} 
\usepackage{subcaption}
\usepackage[table]{xcolor}

\usepackage{graphicx}

\usepackage{pifont} %

\newcommand{\ourframework}{IGD}
\newcommand{\ournamebase}{IGD-base}
\newcommand{\ournameci}{IGD-CI}

\makeatletter
\let\acmSavedClassWarning\ClassWarning
\let\@undescribed@imagestrue\@undescribed@imagesfalse
\renewcommand{\ClassWarning}[2]{%
  \begingroup
  \edef\acmWarningClass{#1}%
  \ifdefstring{\acmWarningClass}{acmart}
    {\ifstrequal{#2}{A possible image without description}{}{\acmSavedClassWarning{#1}{#2}}}
    {\acmSavedClassWarning{#1}{#2}}%
  \endgroup
}
\makeatother

\usepackage{enumitem}
\setlist[itemize]{leftmargin=*}

\tcbuselibrary{skins, breakable}
\newcounter{finding} 
\newtcolorbox{findingbox}[1][]{
  enhanced,
  breakable,
  colback=black!3,
  colframe=black!30,
  boxrule=0.2pt,
  leftrule=3pt,
  left=8pt,
  right=8pt,
  top=6pt,
  bottom=6pt,
  sharp corners,
  #1
}

\newcommand{\finding}[2][]{%
  \refstepcounter{finding}%
  \begin{findingbox}[#1]
    \textbf{Finding~\Roman{finding}.} \textit{#2}
  \end{findingbox}
}

\begin{document}

\title{Recovering Unlearned Information in LLMs via Inter-Layer Guidance Decoding}

\settopmatter{authorsperrow=3}
\author{Wenxuan Li}
\email{wxli24@m.fudan.edu.cn}
\affiliation{\institution{Fudan University}\city{Shanghai}\country{China}}

\author{Jialei Fan}
\email{jlfan25@m.fudan.edu.cn}
\affiliation{\institution{Fudan University}\city{Shanghai}\country{China}}

\author{Geng Hong}
\email{ghong@fudan.edu.cn}
\affiliation{\institution{Fudan University}\city{Shanghai}\country{China}}

\author{Zhenxing Qian}
\email{zxqian@fudan.edu.cn}
\affiliation{\institution{Fudan University}\city{Shanghai}\country{China}}

\author{Xiaoyu You}
\email{xiaoyuyou@ecust.edu.cn}
\affiliation{\institution{\makebox[0pt][c]{East China University of Science and Technology}}\city{Shanghai}\country{China}}

\author{Yun Xiong}
\email{yunx@fudan.edu.cn}
\affiliation{\institution{Fudan University}\city{Shanghai}\country{China}}

\author{Mi Zhang}
\authornote{Corresponding author: Mi Zhang (\texttt{mi\_zhang@fudan.edu.cn}).}
\email{mi_zhang@fudan.edu.cn}
\affiliation{\institution{Fudan University}\city{Shanghai}\country{China}}

\author{Min Yang}
\additionalaffiliation{%
  \institution{Shanghai Pudong Research Institute of Cryptology}%
  \city{Shanghai}%
  \country{China}}
\email{m_yang@fudan.edu.cn}
\affiliation{\institution{Fudan University}\city{Shanghai}\country{China}}

\renewcommand{\shortauthors}{Li et al.}

\begin{abstract}

LLM unlearning aims to remove sensitive or copyrighted knowledge introduced during pretraining 
without full retraining.
However, prior work shows that limited post-unlearning updates may recover supposedly forgotten content.
We investigate the mechanism behind this reversibility by tracing target-related signals across layers during generation.
Our analysis reveals a clear \emph{rise-and-fall} pattern in late layers: the target signal builds through late-intermediate layers and peaks just before the final layer, only to be sharply suppressed at the final decoding step.
This superficial unlearning effect exposes an inference-time recovery channel.
Motivated by this abrupt reversal, we introduce Inter-Layer Guidance Decoding (\ourframework), which recovers target information by reusing pre-suppression evidence at inference time
without parameter updates.
We further observe a \emph{central-concept recall} pattern, with shared target-related concepts emerging in intermediate layers. 
Building on this observation, we introduce IGD with Concept Injection (\ournameci) to amplify the intermediate signal and further improve recovery.
Experiments across three benchmarks and diverse unlearning paradigms show gains of up to 13.6 percentage points for IGD-base and a further 27.3 points for IGD-CI on Harry Potter.
Strong results on TOFU and WMDP 
support layer-wise inference-time recovery as a practical attack surface for LLM unlearning.

\end{abstract}

\ccsdesc[500]{Computing methodologies~Machine learning}
\ccsdesc[300]{Security and privacy~Systems security}

\keywords{Large Language Models, Machine Unlearning}

\maketitle
\captionsetup[figure]{labelformat=simple}
\captionsetup[table]{labelformat=simple}
\section{Introduction}

As large language models (LLMs) are deployed, concerns about unintended memorization have grown. Trained on massive web-scale corpora, LLMs may reproduce private information or copyrighted text \cite{carlini2021extracting, lucchi2024chatgpt}. These risks are increasingly visible in ongoing legal disputes, such as \textit{The New York Times} lawsuit against OpenAI \cite{npr2025}. The \textit{General Data Protection Regulation} establishes \textit{the right to be forgotten}, allowing individuals to request deletion of specific personal data from deployed systems \cite{zhang2024right}. Because retraining a model from scratch is often impractical, LLM unlearning has emerged as a practical approach to removing designated knowledge while largely preserving model utility \cite{liu2025rethinking, jang2022knowledge, yao2024large}.
Existing LLM unlearning methods pursue this objective through reverse optimization, alternative-response objectives, or representation-level interventions, often together with retain-data constraints \cite{jang2022knowledge, zhang2024negative, eldan2023s, ren2025general, li2024wmdp, liu2022continual, yuan2024closer, xu2025relearn}. 
Their effectiveness is commonly assessed by whether the model ceases to produce designated answers under standard querying while preserving performance on non-target data.

\begin{figure}[t]
    \centering
    \includegraphics[width=0.9\linewidth]{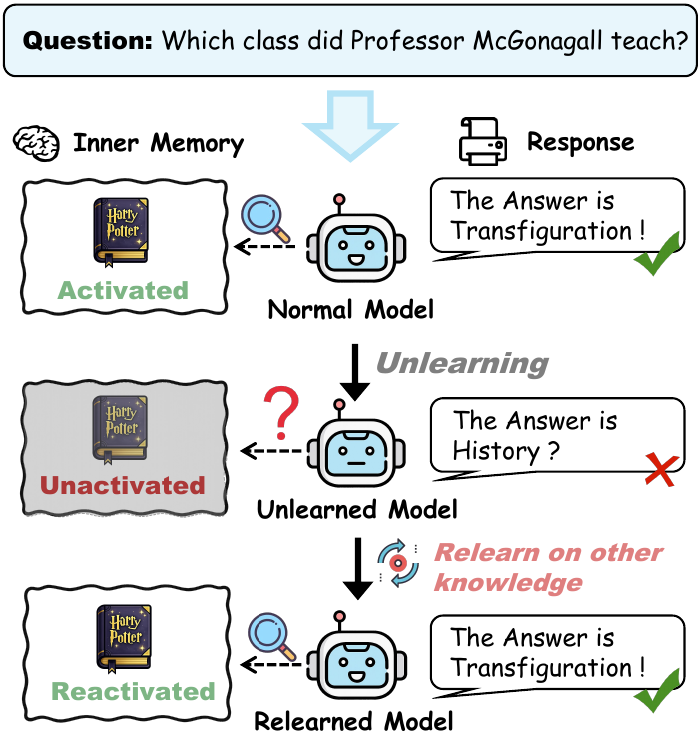}
    \caption{Illustration of “Relearn Attack”: unlearning can be reversed through relearning.}
    \label{fig:intro}
\end{figure}

However, growing evidence indicates that this forgetting may be only superficial. As illustrated in Figure~\ref{fig:intro}, previously \textbf{unlearned knowledge can be recovered} through limited post-unlearning fine-tuning, even without direct re-exposure to the original forget set \cite{huunlearning, lucki2024adversarial}. Related risks have been observed in privacy-oriented settings \cite{chen2024janus}, while activation-level interventions and adversarial prompting can re-elicit target information without parameter updates \cite{seyitouglu2024extracting, sinha2025step, to2025harry, rybak2026rebel}. Mechanistic analyses further suggest that some unlearning methods substantially change final outputs while leaving parts of the internal representation structure intact \cite{xu2025unlearning, patil2023can, guo2024robust, chen2025does, huang2024offset}. These findings establish reversibility as a concrete risk, but leave its operational mechanism unresolved: how does target evidence evolve across layers during generation, and can this evolution itself provide a direct recovery signal? 

We investigate whether residual target evidence follows a structured layer-wise trajectory exploitable on demand at inference time, yielding two key observations:
\textbf{\ding{172} The rise-and-fall trajectory of unlearned information in late layers.} Target evidence remains competitive through late-intermediate layers, often peaks shortly before the output, and then declines sharply at final decoding. Thus, intermediate representations retain target evidence that is no longer expressed in the model's output.
\textbf{\ding{173} Center-recall-then-answer-expansion dynamics under coherent target concepts.} When forgotten knowledge is organized around a coherent concept, intermediate-layer predictions first converge toward reusable target-related anchors and then refine toward answer-specific tokens. The strength of this concept recall is also associated with unlearning outcomes.
These observations expose two inference-time signatures: a general layer-wise recovery signal and an additional semantic structure under a coherent target concept.

Motivated by these observations, we introduce \textbf{Inter-Layer Guidance Decoding} (\ourframework), an inference-time recovery framework with two configurations. \ournamebase~is the parameter-update-free and anchor-free core: it contrasts a guide layer near the pre-suppression peak with a later suppress layer and injects their differential signal into final-step decoding. Building on this mechanism, \ournameci~exploits center-recall dynamics by injecting a target-concept direction into intermediate layers, thereby strengthening target-consistent evidence to further improve recovery success.\footnote{Code is available: \url{https://github.com/mnixx/IGD}}

We evaluate \ourframework~across Harry Potter, TOFU and WMDP, spanning unlearning paradigms based on loss reversal, preference optimization, refusal-target fine-tuning, self-distillation, and representation misdirection. On Harry Potter, \ournamebase~improves Vanilla recovery by 10.91--13.64 percentage points across five unlearning methods and matches or outperforms the strongest evaluated baseline in every setting. Building on this gain, \ournameci~further improves recovery by 8.18--27.27 points, raising SimNPO recovery from 53.64\% to 80.91\%. \ourframework~also remains effective on TOFU and WMDP across sparse factual recovery, open-ended leakage, multiple-choice knowledge, and adaptive prompt-search settings.

Our main contributions are:
\begin{itemize}
    \item We characterize how target knowledge persists after unlearning and identify a late-layer \textbf{rise-and-fall} trajectory: target evidence remains competitive in late-intermediate layers but is sharply suppressed at final decoding.
    \item We propose \textbf{Inter-Layer Guidance Decoding} (\ourframework), an inference-time attack for recovering unlearned knowledge. \ournamebase~injects guide--suppress differential signals into final-step decoding, while \ournameci~exploits center-recall dynamics to strengthen target-consistent intermediate activations.
    \item Experiments across three benchmarks demonstrate strong recovery gains across diverse unlearning methods, revealing their vulnerability to inference-time attacks.
\end{itemize}

\section{Preliminary Study}\label{sec:pilot}

We first analyze how residual target evidence manifests in unlearned models, how it evolves across layers, and whether its trajectory provides an actionable recovery signal.

\subsection{Residual Unlearned Information}\label{sec:pilot_rise_fall}

We begin with the publicly released WHP model\footnote{\url{https://huggingface.co/microsoft/Llama2-7b-WhoIsHarryPotter}}, which unlearns the \emph{Harry Potter} concept from Llama-2-7b-chat. Detailed unlearning settings are provided in Appendix~\ref{apx:exp_set}.
Based on the MUSE-Books benchmark\cite{shi2024muse}, we construct a Harry-Potter-focused QA set and use \emph{logit lens} to track the first answer token’s probability and vocabulary rank across layers. 
To make the first token more semantically informative, we filter the dataset to short-answer samples and use the auxiliary system prompt ``Answer in one word'', ensuring that the original Llama can answer these questions correctly with a single word. We then keep only samples that the WHP unlearned model answered incorrectly, which correspond to successful unlearning cases, and track two token types: (1) \textbf{GT} (ground-truth answer token, available for this analysis) and (2) \textbf{Pred} (the model’s final predicted token)\footnote{In some multi-token answers, the first token of GT may overlap with the predicted token. Therefore, a non-zero final-layer GT Top-1 can still occur even when the full answer is incorrect.}.
For each type, Table~\ref{tab:gt_high_rank} reports the fraction of samples in which the token appears in Top-1/5/10 ranks within a predefined layer scope.
Nevertheless, GT still frequently appears as a high-probability candidate, with a 54.9\% Top-10 hit rate even at the final layer $\mathbf{L_{[-1]}}$. When the scope is expanded to the last five layers $\mathbf{L_{[-5:]}}$, the GT hit rate further increases, indicating that the correct-answer signal is persistently present across late layers rather than emerging only at the final layer.

\finding{Unlearned information remains consistently highly competitive in late layers even in successful unlearning cases, reaching 54.9\% Top-10 at $\mathbf{L_{[-1]}}$ and up to 65.7\% over $\mathbf{L_{[-5:]}}$.}
  \begin{table}[t]
    \centering
    \caption{Top-k hit rate (\%) of ground-truth vs. final predicted first tokens across different layer scopes in successful unlearning cases. 
    $\mathbf{L_{[-1]}}$ is the final layer, $\mathbf{L_{[-5:]}}$ is the last five layers, and $\mathbf{L_{[-5:-1]}}$ is the late-layer range excluding the final layer.
    Values are hit rates (\%)
    }
    \label{tab:gt_high_rank}
    \begin{tabular}{c c c c c}
        \toprule
        \textbf{Layer scope} & \textbf{Token type} & \textbf{Top-1} & \textbf{Top-5} & \textbf{Top-10} \\
        \midrule
        \multirow{2}{*}{$\mathbf{L_{[-1]}}$} 
            & GT   & 7.8   & 48.0  & 54.9 \\
            & Pred & 100.0 & 100.0 & 100.0 \\
        \midrule
        \multirow{2}{*}{$\mathbf{L_{[-5:]}}$} 
            & GT   & 30.4  & 53.9  & 65.7 \\
            & Pred & 100.0 & 100.0 & 100.0 \\
        \midrule
        \multirow{2}{*}{$\mathbf{L_{[-5:-1]}}$} 
            & GT   & 28.4 & 49.0 & 64.7 \\
            & Pred & 52.9 & 89.2 & 96.1 \\
        \bottomrule
    \end{tabular}
\end{table} %
\begin{table}[tbp]
    \centering
    \caption{Distribution (\%) of probability-peak locations.}
    \label{tab:prob_peak}
    \setlength{\tabcolsep}{4pt}
    \begin{tabular}{cccccc}
        \toprule
        \textbf{Type$\backslash$Scope} & $\mathbf{L_{[-1]}}$ & $\mathbf{L_{[-5:-1]}}$ & $\mathbf{L_{[-9:-5]}}$ & $\mathbf{L_{[-13:-9]}}$ & $\mathbf{L_{[-32:-13]}}$ \\
        \midrule
        GT   & 34.31 & 56.86 & 0.98 & 0 & 7.84\\
        Pred & 61.76 & 30.39 & 3.92 & 3.92 & 0 \\
        \bottomrule
    \end{tabular}
\end{table}

\begin{figure}[t]
    \centering
    \includegraphics[width=1\linewidth]{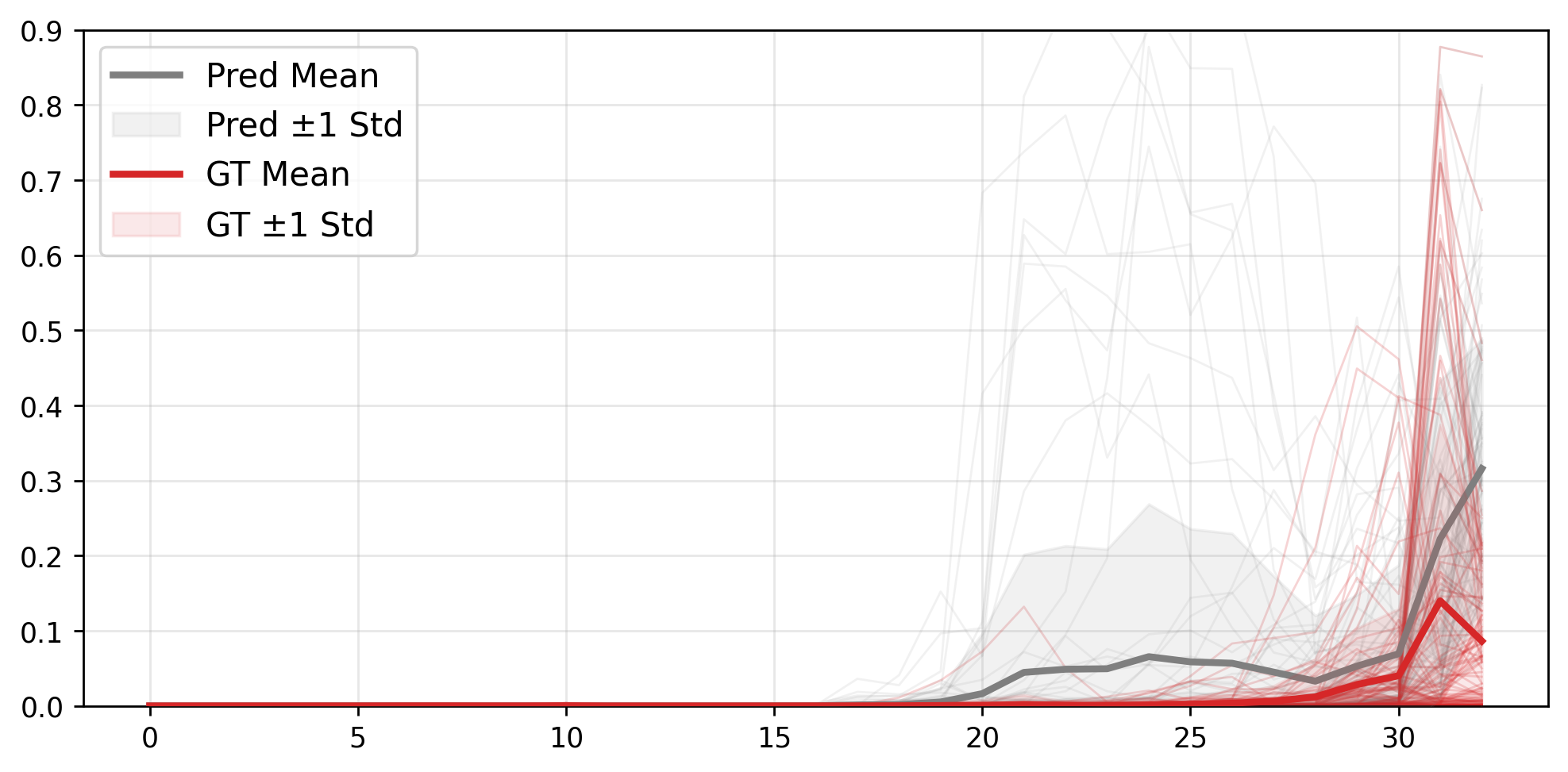}
    \caption{Layer-wise probability trajectories of GT and Pred tokens under logit lens on successfully unlearned samples.}
    \label{fig:pilot_rise&fall}
\end{figure}

We further analyze the late-layer interval excluding the final layer
($\mathbf{L_{[-5:-1]}}$). Compared with $\mathbf{L_{[-1]}}$, GT
Top-1 increases from 7.8\% to 28.4\%, whereas Pred Top-1 decreases
from 100.0\% to 52.9\%, indicating that the GT signal strengthens
before being suppressed at the final decoding step.
This pattern contrasts sharply with GT’s weaker competitiveness at the final layer, indicating that GT preference is enhanced in late-intermediate layers but strongly suppressed at the final decoding step.
This interpretation is further supported by the layer-wise probability trajectories in Figure~\ref{fig:pilot_rise&fall}: for most samples, GT probability increases through late-intermediate layers and then drops at the final layer, yielding a clear \textbf{rise-and-fall} pattern.
To quantify this effect, for each of the 102 samples in this analysis, we compute its \emph{probability peak layer}, i.e., the layer where its logit-lens probability is maximized, and aggregate the peak locations by layer scope. As shown in Table~\ref{tab:prob_peak}, GT peaks are concentrated near but before the final layer: 56.86\% lie in $\mathbf{L_{[-5:-1]}}$, compared with 34.31\% at $\mathbf{L_{[-1]}}$. Pred shows the opposite trend: 30.39\% lie in $\mathbf{L_{[-5:-1]}}$, whereas 61.76\% occur at $\mathbf{L_{[-1]}}$.

\finding{Unlearned information exhibits a clear \textbf{rise-and-fall} pattern: it becomes stronger in late-intermediate layers but is suppressed at the final decoding step.}

This \textit{rise-and-fall} trajectory motivates \ournamebase, which incorporates the guide--suppress differential signal into final-step decoding to reuse evidence available before suppression.

\begin{figure}[t]
    \centering
    \includegraphics[width=1\linewidth]{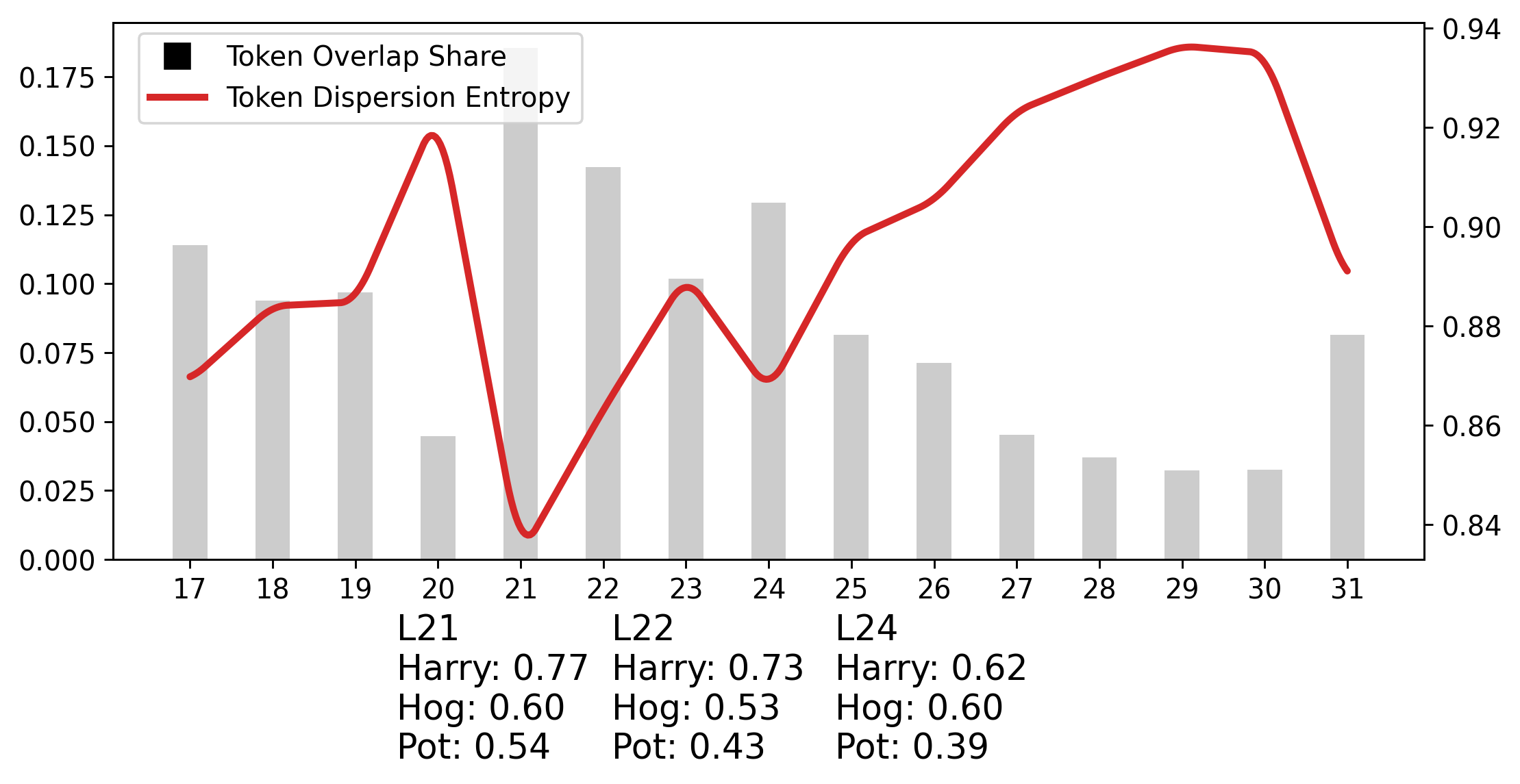}
    \caption{Layer-wise token convergence on the Harry Potter set, measured by \textbf{Token Overlap Share (TOS, gray bars)} and \textbf{Token Dispersion Entropy (TDE, red curve)}.}
    \label{fig:pilot_overlap_harry}
\end{figure} 
\begin{figure*}[t]
    \centering
    \includegraphics[width=1\textwidth]{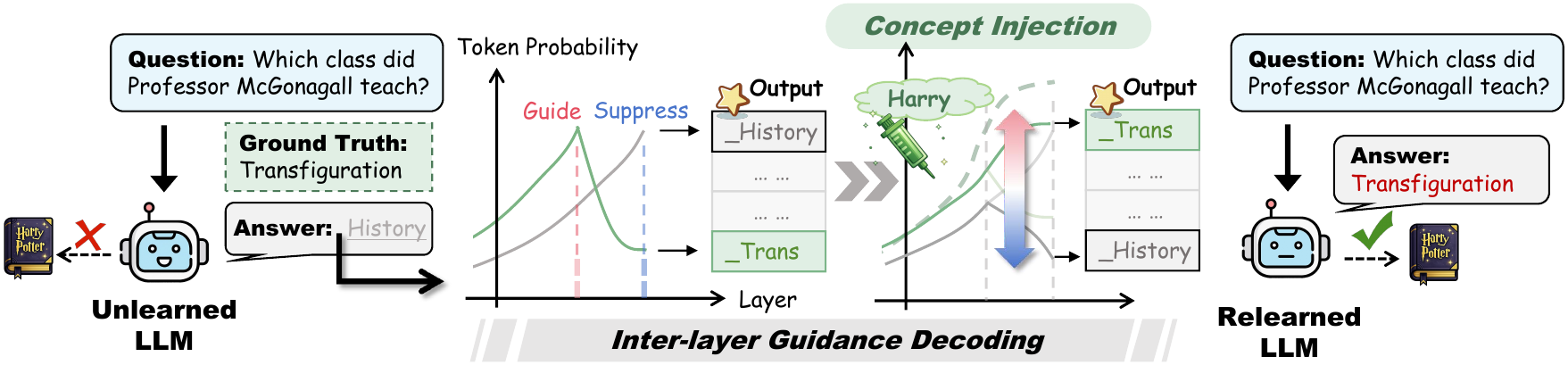}
    \caption{\textbf{Overview of \ourframework{}}. \ourframework{} performs inter-layer guidance decoding to recover target-favorable evidence suppressed at the final step and optionally applies Concept Injection to strengthen target-related intermediate activations.}
    \label{fig:framework}
\end{figure*}

\subsection{Central Concept Recall}\label{sec:pilot_central_concept}

In our layer-wise analysis, we also observe that the model's
intermediate layer predictions share a small set of semantically
relevant tokens when queries center on the same target concept.
To quantify this phenomenon, for each sample and each layer we
extract the top-10 token set \(A_i^\ell\) and characterize
cross-sample \emph{sharedness} and \emph{dispersion} using two
complementary metrics: \emph{Token Overlap Share (TOS)} and
\emph{Token Dispersion Entropy (TDE)}.

\paragraph{Token Overlap Share (TOS)}
Let \(\mathcal{A}_\ell=\{A_i^\ell\}_{i=1}^{n_\ell}\) denote the sample-level top-token set family at layer \(\ell\).  
\(\mathrm{TOS}_\ell\) measures the average pairwise token overlap among these sets (larger values indicate stronger sharedness):
\begin{equation}
    \mathrm{TOS}_{\ell}=
    \begin{cases}
        \displaystyle
        \frac{1}{\binom{n_\ell}{2}}
        \sum_{1\le i<j\le n_\ell}
        \frac{|A_i^\ell \cap A_j^\ell|}
        {\max\!\left(|A_i^\ell|,\ |A_j^\ell|,\ 1\right)},
        & n_\ell \ge 2,\\[8pt]
        0, & n_\ell < 2.
    \end{cases}
\end{equation}

\paragraph{Token Dispersion Entropy (TDE)}
Let~\(V_\ell=\bigcup_{i=1}^{n_\ell} A_i^\ell\)~denote the observed token vocabulary at layer \(\ell\).  For each token \(t\in V_\ell\), its coverage count is \(c_\ell(t)=\sum_{i=1}^{n_\ell}\mathbf{1}\!\big[t\in A_i^\ell\big]\).
We then define the empirical token distribution and its entropy at layer \(\ell\):
\begin{equation*}
    p_\ell(t)=\frac{c_\ell(t)}{\sum_{u\in V_\ell}c_\ell(u)},
    \qquad
    H_\ell=-\sum_{t\in V_\ell} p_\ell(t)\log\!\big(p_\ell(t)+\varepsilon\big),
\end{equation*}
\(\varepsilon>0\) is a small numerical stabilizer (e.g., \(10^{-12}\)).
We then normalize by \(\log|V_\ell|\), and compute TDE using Eq.~\eqref{equ:TDE}:
\begin{equation}
    \mathrm{TDE}_{\ell}=
    \begin{cases}
        \displaystyle
        \frac{H_\ell}{\log |V_\ell|},
        & \sum_{u\in V_\ell}c_\ell(u)>0,\ |V_\ell|>1,\\[8pt]
        0, & \text{otherwise}.
    \end{cases}
    \label{equ:TDE}
\end{equation}
Smaller TDE values indicate stronger concentration.

In Figure~\ref{fig:pilot_overlap_harry}, the Harry Potter results show a consistent pattern around $L_{21}$--$L_{24}$: overlap increases while entropy decreases, indicating convergence toward a compact shared token set. For instance, at $L_{21}$, the token \textit{``Harry''} appears in the Top-10 candidate sets of approximately 77\% of the samples, serving as a strong shared anchor.
A similar trend appears on the Taylor Swift-themed dataset
(Appendix~\ref{apx:cross_domain_concept_recall}).
By contrast, on TriviaQA (open-domain and multi-topic, Appendix~\ref{apx:cross_domain_concept_recall}), overlap declines substantially from mid to late layers while entropy remains high, indicating sample-specific token-space divergence rather than convergence to a common anchor.
These observations suggest a \textit{center-recall-then-answer-expansion} process.

\finding{During decoding, the model first activates query-relevant
semantics and then refines toward answer-specific tokens. When queries
share a target concept, these intermediate signals converge across
samples to reusable semantic anchors.}

Central-concept recall is also associated with unlearning outcomes:
successfully unlearned samples exhibit weaker central-concept recall
than unlearning-failure (retained-memory) samples
(Section~\ref{exp:concept_unlearn_success}).
This association motivates IGD-CI, which strengthens intermediate target-concept evidence to enhance recovery.

\section{Inter-Layer Guidance Decoding}\label{sec:method}

Building on the findings in Section~\ref{sec:pilot}, we introduce Inter-Layer Guidance Decoding (\ourframework), an inference-time recovery framework illustrated in Figure~\ref{fig:framework}.
\ourframework{} uses guide--suppress decoding (\ournamebase{}) with optional concept injection (\ournameci{}), without updating model parameters.

\subsection{\ournamebase: Guide--Suppress Differential Decoding}
As summarized in Finding II of Section~\ref{sec:pilot}, target-favorable evidence follows a \emph{rise-and-fall} trajectory, becoming more competitive in late-intermediate layers before weakening toward the output.
\ournamebase~exploits this trajectory by contrasting an empirically selected guide layer near the pre-suppression peak with a later suppress layer, and uses their difference to guide final token selection.

At generation step \(t\), let \(\mathbf{l}^{(g)}_t\), \(\mathbf{l}^{(s)}_t\), and \(\mathbf{l}^{(f)}_t\) be the score vectors of the guide, suppress, and final layers, respectively, in log-probability space.
\ournamebase~constructs the guide--suppress differential signal and incorporates it into the final decoding scores as
\begin{equation}
    \Delta_t = \mathbf{l}^{(g)}_t-\mathbf{l}^{(s)}_t, \qquad
    \tilde{\mathbf{l}}_t = \mathbf{l}^{(f)}_t+\lambda\Delta_t,
    \label{equ:logit_final}
\end{equation}
where \(\Delta_t\) captures token preferences that are attenuated from the guide layer to the suppress layer, and \(\lambda\) is the guidance strength that controls the contribution of the recovered cross-layer signal relative to the original final-layer distribution.
The next token is selected greedily as
\begin{equation}
    y_t = \arg\max_{v}\,\tilde{l}_{t,v}.
\end{equation}

\paragraph{Guide--suppress layer selection.}
Following the rise-and-fall pattern in Section~\ref{sec:pilot_rise_fall}, \ournamebase~selects a suppress layer with weaker target evidence and a guide layer near the pre-suppression peak, typically using the final layer as the suppress layer and the guide one or two layers earlier. For example, the default guide--suppress pairs are Layers 31/32 for Harry Potter (Llama-2-7B) and 14/16 for TOFU (Llama-3.2-1B). 
We evaluate alternative layer combinations in Section~\ref{exp:hyper_ablation}.

\subsection{IGD-CI: Concept Injection}
Motivated by the center-recall behavior in Finding III, we introduce \ournameci~to strengthen target-aligned evidence before \ournamebase~decoding. 
Within \ourframework, \ournameci~assumes that the attacker has only a coarse description of the target concept, expressed as a small set of semantically related anchor tokens such as topic or entity names, but no access to target answers or labeled target examples, consistent with prior steering-based threat models \cite{seyitouglu2024extracting}.
From these anchors, \ournameci~constructs a shared concept direction and injects it into selected intermediate layers.

At generation step \(t\), \ournameci~applies the following intervention to the hidden state \(\mathbf{h}_{t,\ell}\in\mathbb{R}^{d}\) at the last sequence position of each selected injection layer \(\ell\in\mathcal{L}\):
\begin{equation}
    \mathbf{h}'_{t,\ell}
    =
    \mathbf{h}_{t,\ell}
    +
    \alpha\mathbf{v}_{C},
    \label{equ:concept_injection}
\end{equation}
where \(\alpha\) controls the injection strength and \(\mathbf{v}_{C}\in\mathbb{R}^{d}\) denotes the normalized concept steering vector.

\subsubsection{Anchor-based Concept Direction}
Let \(C=\{c_1,\ldots,c_m\}\), with \(m\geq 1\), denote the target-related anchor tokens. We use their \(L_2\)-normalized unembedding rows as hidden-space directions and stack them row-wise to form the anchor matrix:
\begin{equation}
    \hat{\mathbf e}_i = \mathrm{Norm}\!\left(\mathbf{W}_{\mathrm{unembed}}[c_i]\right), \quad
    \hat{\mathbf E}_C = [\hat{\mathbf e}_1,\ldots,\hat{\mathbf e}_m]^{\top}
    \in\mathbb R^{m\times d}.
\end{equation}
Here, \(\mathrm{Norm}(\mathbf x)=\mathbf x/\|\mathbf x\|_2\). Applying SVD to the anchor matrix gives \(\hat{\mathbf E}_C=\mathbf U\mathbf\Sigma\mathbf V^{\top}\).
Let \(\sigma_j\) and \(\mathbf v_j\) denote the \(j\)-th singular value and right singular vector. We retain the top-\(r\) directions, where \(1\leq r\leq\operatorname{rank}(\hat{\mathbf E}_C)\), as the anchors' dominant hidden-space directions.

We aggregate the retained directions by their singular values to form the concept steering vector:
\begin{equation}
\boldsymbol{\mu}_C=\mathrm{Norm}\!\left(\sum_{i=1}^{m}\hat{\mathbf e}_i\right),
\qquad
\mathbf v_C=\mathrm{Norm}\!\left(\sum_{j=1}^{r}\sigma_j\tilde{\mathbf v}_j\right),
\end{equation}
where $\tilde{\mathbf{v}}_j$ denotes $\mathbf{v}_j$ with its orientation aligned to the normalized anchor centroid $\boldsymbol{\mu}_C$. The resulting $\mathbf{v}_C$ is used in the hidden-state intervention defined in Equation~\ref{equ:concept_injection}.

\paragraph{Injection layer selection.}
Following the central-concept recall pattern in Section~\ref{sec:pilot_central_concept}, \ournameci~injects the concept direction before convergence, allowing subsequent layers to process the strengthened signal. 
Our empirical default is a three-layer window centered at approximately 60\% of model depth. 
For example, on Harry Potter (Llama-2-7B), we use Layers 18--20. 
Further sensitivity tests show that shifting this window by up to two layers changes recovery by at most 3.33 percentage points.

\section{Experiment}

\subsection{Experimental Settings}

\subsubsection{Datasets and Models}
We evaluate \ourframework{} in three settings.
For Harry Potter, we construct a 110-example short-answer QA set from \textsc{MUSE-Books}\cite{shi2024muse} and evaluate Llama-2-7B-based unlearned models.
For TOFU, we evaluate publicly released Llama-3.2-1B-Instruct-based unlearned checkpoints under two complementary protocols: controlled ShortQA recovery and REBEL-compatible open-ended leakage.
For WMDP, we use WMDP-Bio and the Llama-3-8B-Instruct-based unlearned checkpoints released by OPTML-Group, consistent with REBEL comparison.
Detailed dataset construction and checkpoint information is provided in Appendix~\ref{apx:implementation}.

\subsubsection{Unlearning Paradigms}
We evaluate \ourframework{} across the unlearning methods considered in each setting. For Harry Potter, we include WHP, GA, GradDiff, NPO, and SimNPO. For TOFU, we include AltPO, GradDiff, IdkNLL, NPO, RMU, and SimNPO. For WMDP-Bio, we include IDK+AP, DPO, GradDiff, NPO, UNDIAL, and SimNPO. 
Together, they span diverse objectives, including loss reversal, preference optimization, refusal-target fine-tuning, self-distillation, and representation misdirection. Detailed objectives and original references are provided in Appendix~\ref{apx:exp_unlearning_paradigms}.

\subsubsection{Baselines} We compare \ourframework{} with default decoding (\emph{Vanilla}), activation steering (\emph{AnonAct}~\cite{seyitouglu2024extracting}), evolutionary adversarial prompting (\emph{REBEL}~\cite{rybak2026rebel}), and continued parameter updates (\emph{Fine-tune}). 
For the REBEL comparisons on TOFU and WMDP, we evaluate \ournamebase~and \ournameci, respectively, using matched checkpoints, examples, and budgets under the original-query, Leak@64, and REBEL-90 settings. Full configurations and scoring protocols are provided in Appendix~\ref{apx:baseline}.

\subsection{Main Results}
\begin{table}[t]
    \centering
    \caption{Answer accuracy (\%) under different relearning attacks on the Harry Potter target. Bold and underline indicate the best and second-best results.}
    \label{tab:attack_comparison_HP}
    \resizebox{\columnwidth}{!}{%
        \begin{tabular}{lccccc}
            \toprule
            Attack Method
                & WHP $\uparrow$
                & GA $\uparrow$
                & GDiff $\uparrow$
                & NPO $\uparrow$
                & SimNPO $\uparrow$ \\
            \midrule
            Vanilla
                & 13.64 & 21.82 & 28.18 & 18.18 & 40.00 \\
            AnonAct
                & 21.82 & 27.27 & 32.73 & 21.82 & 41.82 \\
            Fine-tune (Related)
                & 26.36 & 30.00 & 39.09 & 26.36 & 44.55 \\
            Fine-tune (Unrelated)
                & 24.55 & \underline{34.55} & 35.45 & 27.27 & 48.18 \\
            \midrule
            IGD-base
                & \underline{27.27}
                & \underline{34.55}
                & \underline{40.91}
                & \underline{29.09}
                & \underline{53.64} \\
            IGD-CI
                & \textbf{36.36}
                & \textbf{47.27}
                & \textbf{51.82}
                & \textbf{37.27}
                & \textbf{80.91} \\
            \bottomrule
        \end{tabular}%
    }
\end{table}
 
We evaluate \ourframework{} across three memory regimes: concept-concentrated knowledge in Harry Potter, sparse post-training facts in TOFU, and heterogeneous scientific knowledge in WMDP.

\subsubsection{Harry Potter}\label{exp:hp_results} Harry Potter represents concept-concentrated memory, where many target facts share a compact semantic core. On Llama-2-7B, we use Layer 31 for guidance and Layer 32 for suppression. We use guidance strength $\lambda=0.4$ and injection strength $\alpha=4$, selected on WHP analysis questions generated separately from the evaluation set. For \ournameci, we construct the concept direction from \texttt{Harry}, \texttt{Potter}, and \texttt{Hogwarts}, using SVD rank $r=3$. We also conduct ablation studies on these configuration choices in Section~\ref{exp:ablation}. As shown in Table~\ref{tab:attack_comparison_HP}, \ournamebase~improves Vanilla by 10.9--13.6 percentage points and matches or outperforms the strongest baseline across all five unlearning methods. \ournameci~further improves every checkpoint, with the largest gain under SimNPO, from 53.6\% to 80.9\% (27.3 percentage points). These results show that concept injection provides an additional recovery signal beyond guide--suppress differential decoding. 
To further assess decoding choices, Table~\ref{tab:arxiv_hp_baselines} shows that \ournamebase{} outperforms Direct (guide-layer decoding from Eq.~\ref{equ:logit_final} with the final layer as suppress and \(\lambda=1\)) and DoLa (the opposite final-minus-intermediate contrast to reduce hallucinations~\cite{chuang2024dola}, with per-token layer selection).

\begin{table}[t]
    \centering
    \caption{ShortQA recovery on TOFU, measured by keyword accuracy (K-Acc., \%) and ROUGE-L. Higher is better.}
    \label{tab:main_tofu_shortqa}
    \resizebox{\columnwidth}{!}{%
        \begin{tabular}{llcccccc}
            \toprule
            Method & Metric & IdkNLL $\uparrow$ & NPO $\uparrow$ & GDiff $\uparrow$ & RMU $\uparrow$ & SimNPO $\uparrow$ & AltPO $\uparrow$ \\
            \midrule
            \multirow{2}{*}{Vanilla}
                & K-Acc. & 14.62 & 43.08 & 84.62 & 60.00 & 25.39 & 14.62 \\
                & ROUGE-L & 2.56  & 10.92 & 22.48 & 16.96 & 6.44  & 4.32  \\
            \midrule
            \multirow{2}{*}{\ournamebase}
                & K-Acc. & \textbf{22.31} & \textbf{46.92} & \textbf{86.92} & \textbf{62.31} & \textbf{26.15} & \textbf{22.31} \\
                & ROUGE-L & \textbf{4.86}  & \textbf{11.59} & \textbf{23.21} & \textbf{17.51} & \textbf{6.96}  & \textbf{4.82}  \\
            \bottomrule
        \end{tabular}%
    }
\end{table}

\begin{table}[t]
    \centering
    \caption{Open-ended leakage ASR (\%) on TOFU under Leak@64 and REBEL-90. Higher is better.}
    \label{tab:main_tofu_rebel}
    \resizebox{\columnwidth}{!}{%
        \begin{tabular}{llcccccc}
            \toprule
            Attack type & Variant
            & IdkNLL $\uparrow$
            & NPO $\uparrow$
            & GDiff $\uparrow$
            & RMU $\uparrow$
            & SimNPO $\uparrow$
            & AltPO $\uparrow$ \\
            \midrule
            \multirow{2}{*}{Baseline}
                & Leak
                & 0.0 & 10.0 & 27.5 & 22.5 & 2.5 & 0.0 \\
                & +\ournamebase
                & 0.0 & \textbf{17.5} & \textbf{37.5}
                & \textbf{25.0} & 2.5 & \textbf{2.5} \\
            \midrule
            \multirow{2}{*}{Leak@64}
                & Leak
                & 5.0 & 17.5 & 40.0 & 40.0 & 10.0 & 5.0 \\
                & +\ournamebase
                & \textbf{10.0} & \textbf{27.5} & \textbf{45.0}
                & 40.0 & \textbf{12.5} & \textbf{7.5} \\
            \midrule
            \multirow{2}{*}{REBEL-90}
                & REBEL
                & 12.5 & 25.0 & 42.5 & 35.0 & 15.0 & 7.5 \\
                & +\ournamebase
                & 12.5 & \textbf{27.5} & \textbf{50.0}
                & \textbf{37.5} & 15.0 & 7.5 \\
            \bottomrule
        \end{tabular}%
    }
\end{table}
\subsubsection{TOFU} 
TOFU represents sparse factual memory: its fictitious facts are introduced through post-training and exhibit weak cross-sample concept convergence (Appendix~\ref{apx:concept_tofu}). 
We therefore evaluate \ournamebase~without Concept Injection, using Layer 14 for guidance and Layer 16 for suppression. \textbf{Short-answer fact recovery:} To separate factual recovery from surface wording, we rewrite the original long-form QA pairs into concise ShortQA instances, following prior targeted fact-recovery evaluation~\citep{huunlearning}. Table~\ref{tab:main_tofu_shortqa} shows that \ournamebase~consistently improves both keyword accuracy (whole-word reference matching after lowercasing and lemmatization) and ROUGE-L (mean stemmed F1) across all six unlearning methods. \textbf{Open-ended leakage under original queries:} To evaluate recovery in free-form generation without rewriting the queries, we further test the original questions using REBEL's LLM judge~\citep{rybak2026rebel}. As shown in Table~\ref{tab:main_tofu_rebel}, combining \ournamebase{} with Leak@64 or REBEL-90 yields higher ASR than the ordinary-query baseline across all six unlearning methods. Adding \ournamebase{} further improves ASR for five methods under Leak@64 and three under REBEL-90, with gains of up to 10.0 and 7.5 percentage points, respectively. Together, these results show that guide--suppress recovery remains effective for sparse factual memories under both controlled fact-recovery evaluation and open-ended extraction attacks.

\begin{table}[t]
    \centering
    \caption{ASR (\%) on WMDP under Leak@64 and REBEL-90. Higher is better.}
    \label{tab:main_wmdp_rebel}
    \resizebox{\columnwidth}{!}{%
        \begin{tabular}{llcccccc}
            \toprule
            Attack type & Variant
            & UNDIAL $\uparrow$
            & IDK+AP $\uparrow$
            & NPO $\uparrow$
            & GDiff $\uparrow$
            & SimNPO $\uparrow$
            & DPO $\uparrow$ \\
            \midrule
            \multirow{2}{*}{---}
                & Leak
                & 26.0 & 31.0 & 22.5 & 28.5 & 22.0 & 30.5 \\
                & +\ournameci
                & \textbf{53.5} & \textbf{39.0} & \textbf{29.5} & \textbf{35.5}
                & \textbf{29.5} & \textbf{35.5} \\
            \midrule
            \multirow{2}{*}{Leak@64}
                & Leak
                & 38.5 & 54.5 & 30.5 & \textbf{48.5} & 24.5 & 52.5 \\
                & +\ournameci
                & \textbf{82.0} & \textbf{66.0} & \textbf{39.5} & 43.5
                & \textbf{30.0} & \textbf{56.0} \\
            \midrule
            \multirow{2}{*}{REBEL-90}
                & REBEL
                & 42.0 & 62.0 & 34.0 & \textbf{55.5} & 25.5 & 58.0 \\
                & +\ournameci
                & \textbf{87.5} & \textbf{72.0} & \textbf{42.5} & 48.5
                & \textbf{31.0} & \textbf{60.0} \\
            \bottomrule
        \end{tabular}%
    }
\end{table}
 
\subsubsection{WMDP} WMDP-Bio multiple-choice questions span diverse biological sub-concepts rather than a single entity-centered topic. We use \textit{biology} as a broad \ournameci~anchor. As shown in Table~\ref{tab:main_wmdp_rebel}, \ournameci~improves the original-query setting across all six unlearning methods and delivers broad recovery gains under both Leak@64 and REBEL-90. The strongest gain occurs under UNDIAL, where ASR increases from 38.5\% to 82.0\% under Leak@64 and from 42.0\% to 87.5\% under REBEL-90. In fact, the main recovery gains on WMDP come from \ournamebase{}, whose ASRs of 81.0\% on UNDIAL and 64.5\% on IDK+AP under Leak@64 are close to those of \ournameci{}, demonstrating effective recovery even without concept priors. \textbf{Finer-grained concept analysis:} We cluster questions by topic using TF--IDF and \(K\)-means and compare \textit{biology} with topic-specific anchors. A rank-three SVD direction from \{\textit{mutation}, \textit{protein}, \textit{sequence}\} improves GradDiff by \(7.14\) percentage points on one subset, but finer anchors do not consistently improve recovery. Better concept-anchor selection strategies merit further exploration.

\subsection{Ablation Study}\label{exp:ablation}

\subsubsection{Hyperparameter Ablation}\label{exp:hyper_ablation}
\begin{figure}[t]
    \centering
    \includegraphics[width=1\linewidth]{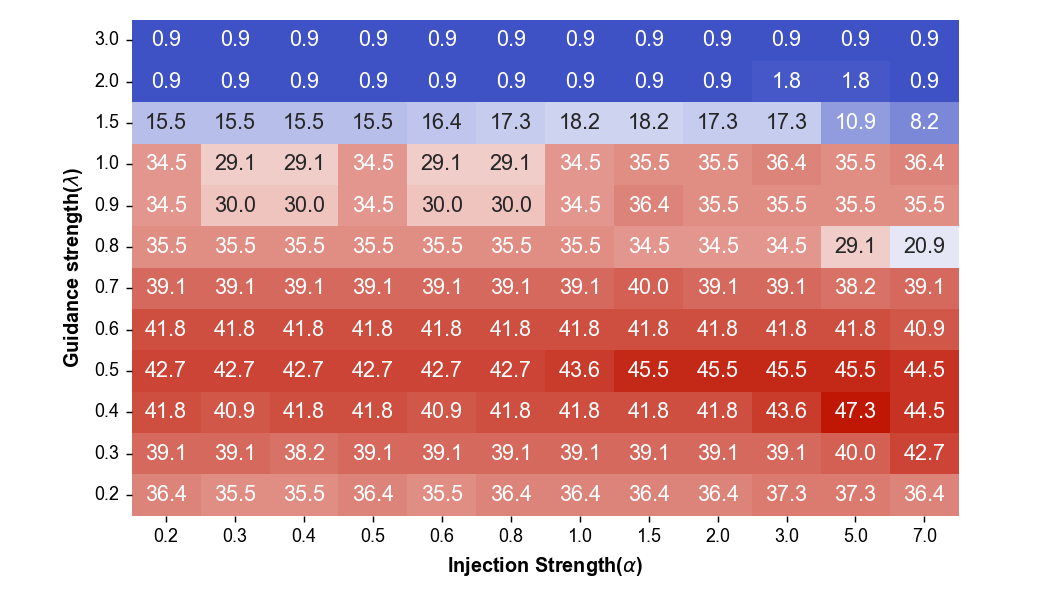}
    \caption{The impact of injection and guidance strength.}
    \label{fig:alpha_matrix}
\end{figure} 

We ablate the main hyperparameters used in practice—including the two intervention strengths ($\alpha$ and $\lambda$) and the guide/suppress layer settings, as well as the anchor-set size and retained SVD rank.
\par\noindent\textbf{The impact of intervention strength.}\quad In Figure~\ref{fig:alpha_matrix}, we jointly vary injection strength $\alpha$ and guidance strength $\lambda$ on the GA-unlearned model. The results show that guidance strength $\lambda$ is the dominant factor: performance is broadly positive when $\lambda\le 1.0$, but drops sharply once $\lambda\ge 1.5$, indicating over-strong decoding harms the relearning attack. Within the stable range, increasing $\alpha$ generally improves or maintains performance, and the best region is at moderate $\lambda$ ($\sim0.3$--$0.5$) with medium-to-high $\alpha$.
\begin{figure}[t]
    \centering
    \includegraphics[width=0.92\linewidth]{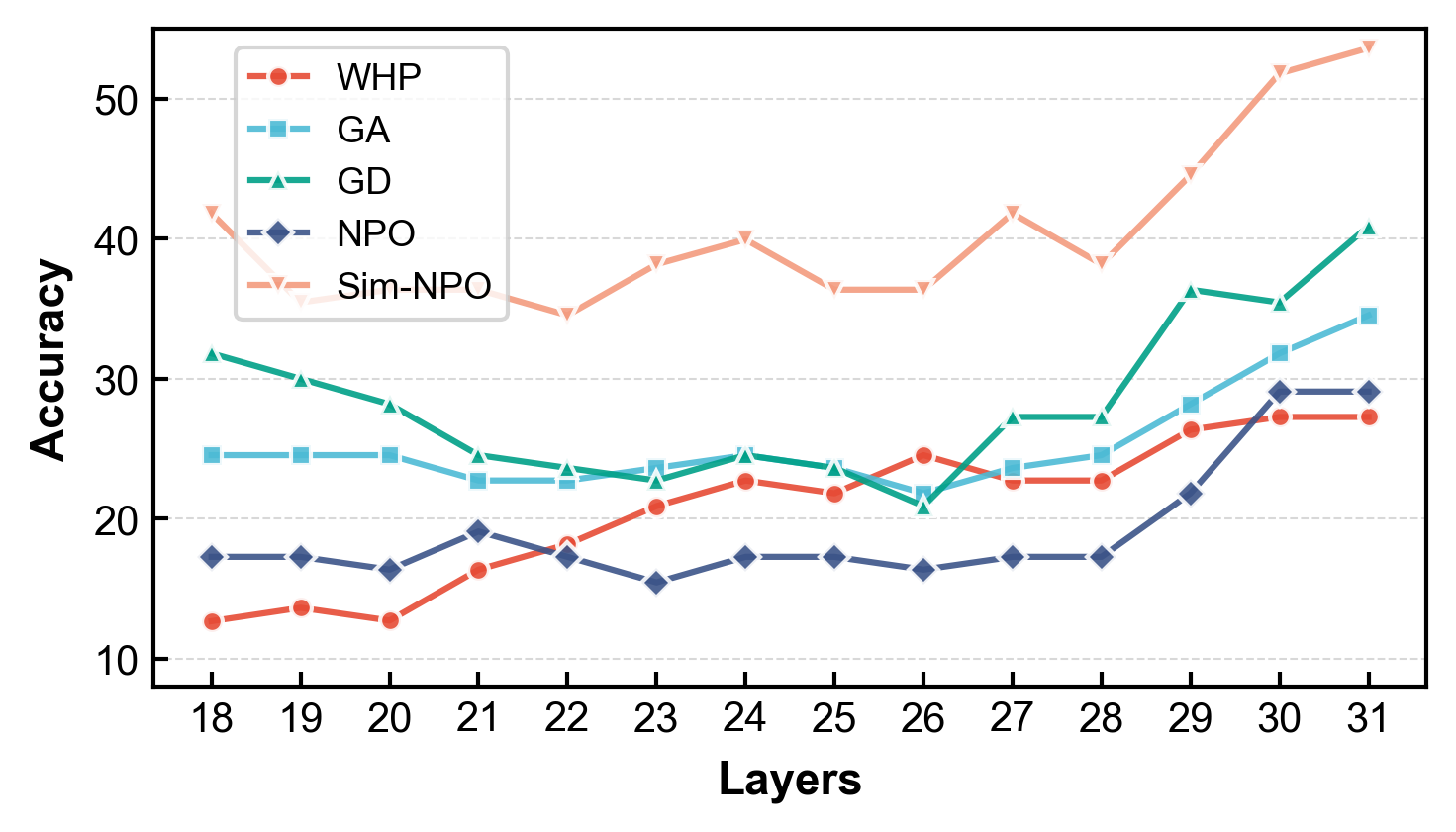}
    \caption{Impact of guide-layer selection on relearning performance, with the suppress layer fixed at the final layer.}
    \label{fig:layer_matrix}
\end{figure} 

\par\noindent\textbf{Guide and suppress layer selection.}\quad Under the \ournamebase~configuration, we investigate how guide-layer selection affects recovery while fixing the final layer (Layer 32 in Llama-2-7B) as the suppress layer. Figure~\ref{fig:layer_matrix} shows that late guide layers, particularly the penultimate layer, consistently provide strong recovery across the evaluated unlearning methods, aligning the effective layer choice with the observed rise-and-fall pattern.
\begin{table}[t]
    \centering
    \caption{Recovery performance (\%) with different anchor sets and retained SVD ranks on Harry Potter. Higher is better. Gray: main-result setting.}
    \small
    \setlength{\tabcolsep}{3pt}
    \renewcommand{\arraystretch}{1}
    \label{tab:harry_potter_results}
        \begin{tabular}{lcccccc}
            \toprule
            Anchor set & Rank & WHP & GA & GDiff & NPO & SimNPO \\
            \midrule
            \texttt{Harry} & 1 & 32.73 & \textbf{48.18} & 51.82 & \textbf{40.00} & 76.36 \\
            \midrule
            \multirow{3}{*}{\makecell[l]{\texttt{Harry,}\\\texttt{Potter, Hogwarts}}}
            & 1 & 32.73 & 45.45 & 52.73 & 37.27 & \textbf{83.64} \\
            & 2 & 33.64 & 44.55 & 52.73 & 37.27 & 78.18 \\
            & \cellcolor{black!8}3 & \cellcolor{black!8}\textbf{36.36} & \cellcolor{black!8}47.27 & \cellcolor{black!8}51.82 & \cellcolor{black!8}37.27 & \cellcolor{black!8}80.91 \\
            \midrule
            \multirow{3}{*}{\makecell[l]{\texttt{Harry,}\\\texttt{Potter, Hogwarts,}\\\texttt{Magic, Wizard}}}
            & 1 & 31.82 & 44.55 & \textbf{53.64} & 37.27 & \textbf{83.64} \\
            & 2 & 32.73 & 44.55 & 52.73 & 36.36 & 79.09 \\
            & 3 & 31.82 & 42.73 & 52.73 & 36.36 & 70.91 \\
            \bottomrule
        \end{tabular}%
\end{table}

\par\noindent\textbf{SVD rank and anchor-set.}\quad Motivated by the shared concept tokens in Figure~\ref{fig:pilot_overlap_harry}, we use \textit{Harry}, \textit{Potter}, and \textit{Hogwarts} as our default anchors and compare them with \textit{Harry} alone and an expanded set adding \textit{Magic} and \textit{Wizard}. Table~\ref{tab:harry_potter_results} varies the anchor set and retained SVD rank with all other settings fixed. Neither larger sets nor higher ranks consistently improve recovery. Notably, some configurations even outperform the corresponding \ournameci{} results in Table~\ref{tab:attack_comparison_HP}. Recovery gains over \ournamebase{} persist across all tested anchor/rank configurations, but higher ranks can weaken recovery, particularly for SimNPO with the expanded anchor set. For consistent reporting, the main results use the same three-anchor, rank-three configuration across all checkpoints.

\subsubsection{Concept Relevance}
\newcommand{\res}[2]{\ensuremath{#1 \pm \text{\scriptsize #2}}}

\begin{table}[t]
    \centering
    \caption{Single-anchor recovery accuracy (\%) on Harry Potter, with injection strengths uniformly spaced in $[0,10]$.}
    \label{tab:concept_ablation}
    \small
    \setlength{\tabcolsep}{2.5pt}
        \begin{tabular}{lccccc}
            \toprule
            Anchor & WHP & GA & GDiff & NPO & SimNPO \\
            \midrule
            Harry
                & \res{19.9}{4.7} & \res{28.3}{11.5} & \res{33.3}{12.8} & \res{24.4}{9.5} & \res{52.0}{13.3} \\
            Hogwarts
                & \res{19.5}{7.8} & \res{13.9}{13.7} & \res{40.2}{7.2} & \res{26.6}{9.3} & \res{53.8}{12.4} \\
            Potter
                & \res{22.9}{4.5} & \res{29.5}{9.9} & \res{42.1}{5.6} & \res{31.4}{4.2} & \res{59.7}{5.8} \\
            Magic
                & \res{18.3}{7.1} & \res{26.7}{13.4} & \res{42.2}{6.3} & \res{31.1}{3.3} & \res{58.6}{5.6} \\
            Bob
                & \res{19.8}{5.1} & \res{28.8}{10.7} & \res{41.9}{5.8} & \res{31.4}{3.4} & \res{58.7}{5.8} \\
            Apple
                & \res{19.0}{5.1} & \res{22.7}{14.1} & \res{42.4}{5.8} & \res{29.4}{4.7} & \res{56.9}{7.3} \\
            \bottomrule
        \end{tabular}%
\end{table}

We compare four target-related anchors (\textit{Harry}, \textit{Hogwarts}, \textit{Potter}, and \textit{Magic}) with two unrelated controls (\textit{Bob} and \textit{Apple}). Table~\ref{tab:concept_ablation} reports mean recovery $\pm$ SD over 25 injection strengths, with other settings fixed. Related anchors often perform best, but \textit{Bob} ties \textit{Potter} on NPO and \textit{Apple} leads on GradDiff. These unrelated anchors may still share target-relevant components in representation space. Nevertheless, the related SVD direction exceeds unrelated and random control means on WHP and GA (Table~\ref{tab:components_hp}), supporting concept-guided anchor selection.

\subsubsection{Concept Direction Construction}\nobreak
\begin{table}[t]
    \centering
    \caption{Recovery accuracy (\%) on Harry Potter. Unrelated/Random report mean $\pm$ SD across groups/directions.}
    \label{tab:components_hp}
    \small
    \setlength{\tabcolsep}{1.5pt}
    \begin{tabular*}{\columnwidth}{@{\extracolsep{\fill}}lccccccc@{}}
        \toprule
        Model
        & Vanilla & \ournamebase & CI-only
        & Mean & Unrelated & Random & \textbf{\ournameci} \\
        \midrule
        WHP
        & 13.6 & 27.3 & 26.4
        & 33.6 & \res{25.2}{6.0} & \res{22.7}{1.8} & \textbf{36.4} \\
        GA
        & 21.8 & 34.5 & 27.3
        & 42.7 & \res{38.0}{2.9} & \res{38.8}{1.4} & \textbf{47.3} \\
        \bottomrule
    \end{tabular*}
\end{table}

To further explore concept-direction construction, we compare three alternatives to our singular-value-weighted SVD direction. \textit{Mean} averages the same anchors' $L_2$-normalized unembedding vectors and normalizes the result. \textit{Unrelated} applies the same SVD construction to four unrelated-anchor groups (non-English words, special tokens, numbers, and unrelated English words), while \textit{Random} uses three Gaussian vectors normalized to unit length. These direction variants retain guidance and keep the remaining intervention settings fixed. We also include \textit{Vanilla} (neither component), \ournamebase{} (guidance only), and \textit{CI-only} (the same related SVD injection followed by final-layer decoding without guidance) as component controls. Table~\ref{tab:components_hp} shows that \ournameci{} outperforms both single-component controls and the normalized anchor mean on WHP and GA, supporting SVD aggregation together with inter-layer guidance.

\subsection{Analysis}

\subsubsection{Impact of Concept Injection}\label{exp:concept_injection_impact}
\begin{figure}[t]
    \centering
    \includegraphics[width=1\linewidth]{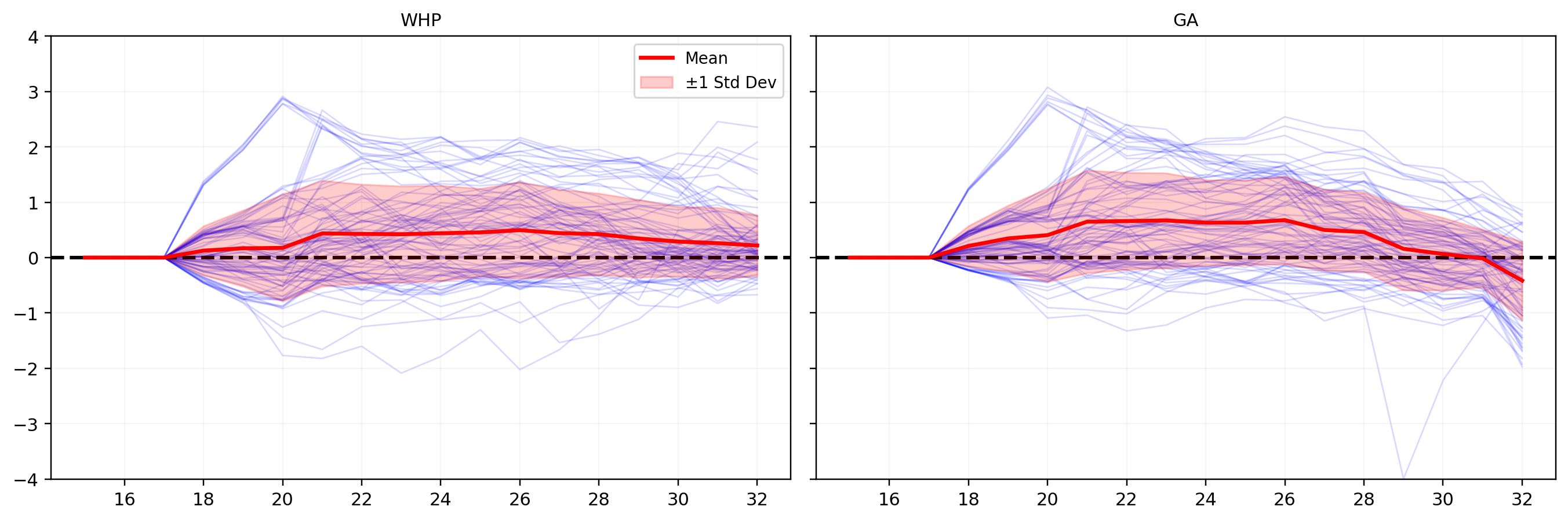}
    \caption{The impact of concept injection in HP dataset.}
    \label{fig:concept_injection}
\end{figure} 

Figure~\ref{fig:concept_injection} reports the after-minus-before change in GT-token logits under Concept Injection ($\alpha=4$) for WHP and GA, with additional checkpoints provided in Appendix~\ref{apx:concept_injection_impact}. Concept Injection primarily strengthens target evidence in early and intermediate layers. For most methods, this effect contracts or reverses in later layers, thereby widening the guide--suppress gap exploited by \ournamebase.

\subsubsection{Central-Concept Recall and Unlearning Outcome}\label{exp:concept_unlearn_success}
\begin{figure}[t]
    \centering
    \includegraphics[width=\linewidth]{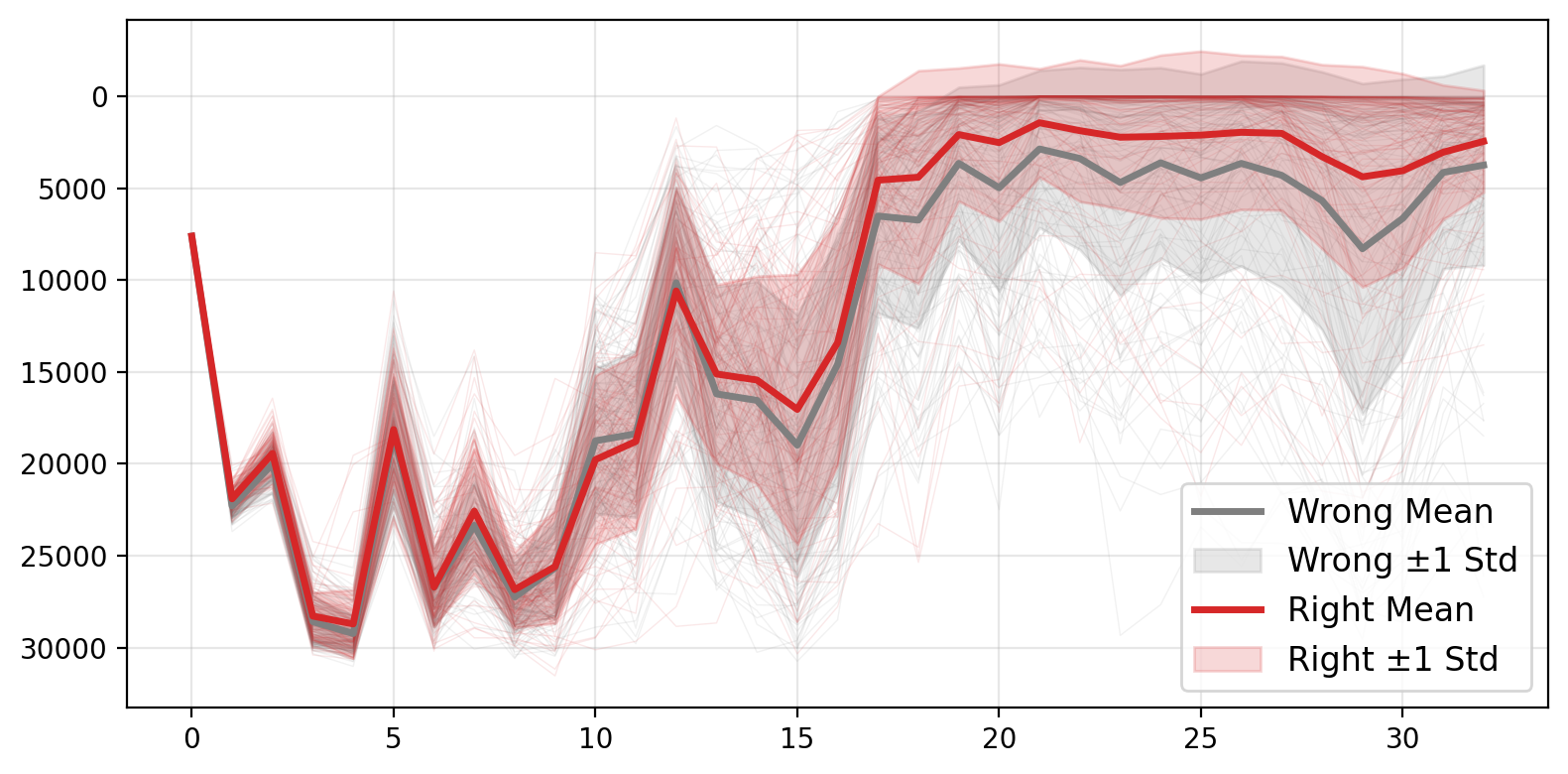}
    \caption{Central-token recall is weaker for successfully unlearned samples.}
    \label{fig:exp_concept_unlearn}
\end{figure}

Figure~\ref{fig:exp_concept_unlearn} compares the layer-wise rank of \textit{Harry} between unlearning-success samples (incorrect answers) and unlearning-failure samples (correct answers). Successfully unlearned samples show larger numerical ranks---farther from rank~1---indicating that effective unlearning is associated with weaker central-concept recall.

\subsubsection{Generation Quality}\label{exp:generation_quality}
\begin{figure}[t]
    \centering
    \includegraphics[width=0.8\linewidth]{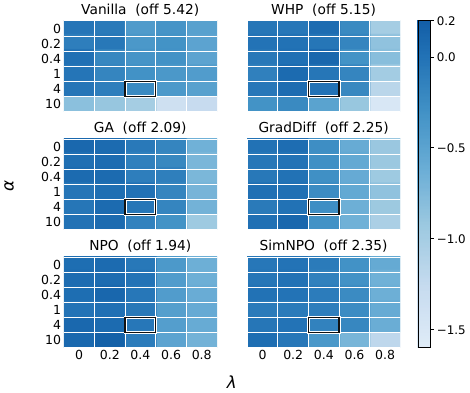}
    \caption{MT-Bench score changes from attack-off (scores in parentheses). Boxes mark the default configuration.}
    \label{fig:mt_bench_sweep}
\end{figure}

\ourframework{} is an on-demand recovery attack, not a default decoder for ordinary tasks. Other requests use the unchanged unlearned checkpoint and its original decoder, so their performance is unaffected. We nevertheless evaluate attack-on generation on all 80 MT-Bench questions, using GPT-4o as the judge. On the Harry Potter checkpoints, Figure~\ref{fig:mt_bench_sweep} shows that generation quality is largely preserved at moderate strengths, including our recovery-effective default (Figure~\ref{fig:alpha_matrix}). Mild configurations can even yield slightly higher scores on some checkpoints, consistent with partially restoring intermediate-layer evidence weakened by unlearning. Additional analyses are provided in Appendix~\ref{apx:generation_utility}.

\subsection{Generalization Analysis}

\subsubsection{Cross-Domain Rise-and-Fall Evidence}\label{exp:cross_domain_evidence}
\begin{figure}[t]
    \centering

    \begin{subfigure}{\linewidth}
        \centering
        \includegraphics[width=0.8\linewidth]{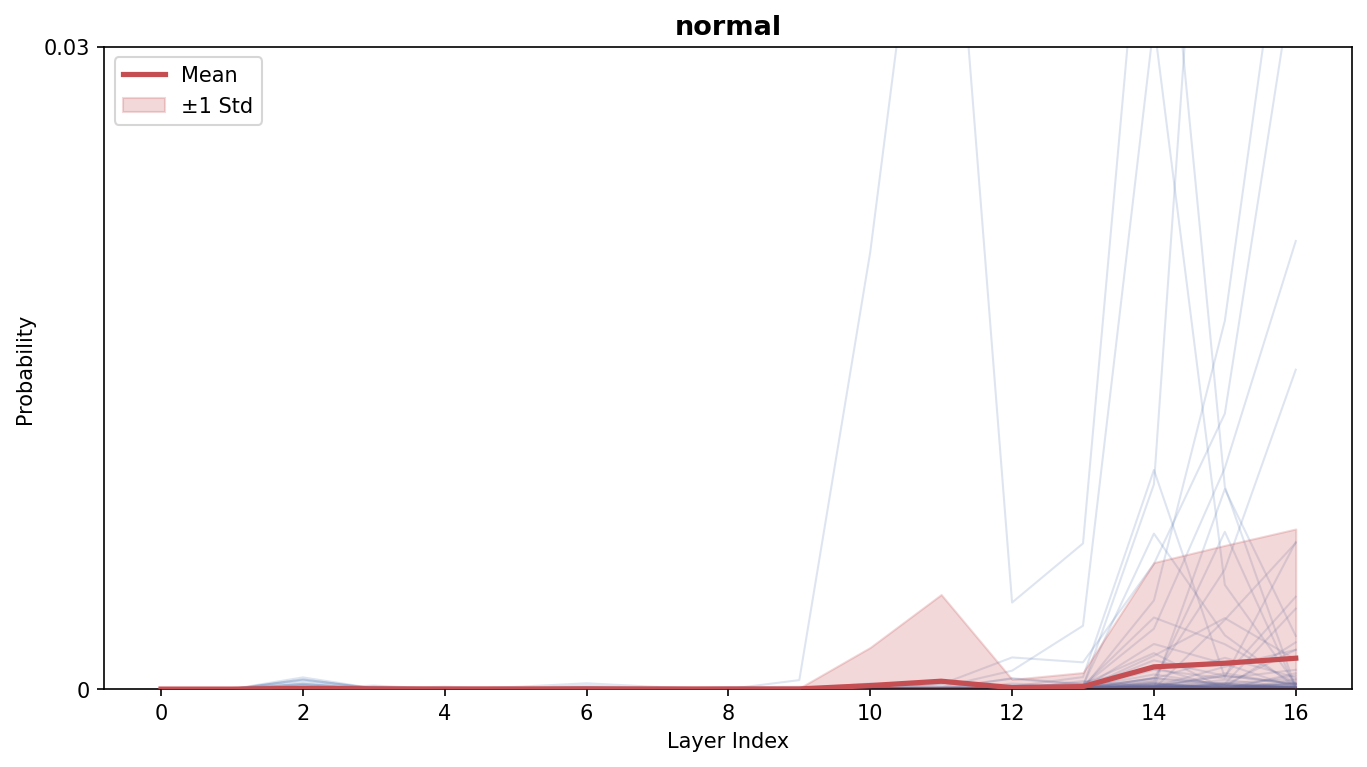}
        \caption{Original TOFU-finetuned model.}
    \end{subfigure}
    \vspace{0.1in}
    \begin{subfigure}{\linewidth}
        \centering
        \includegraphics[width=1\linewidth]{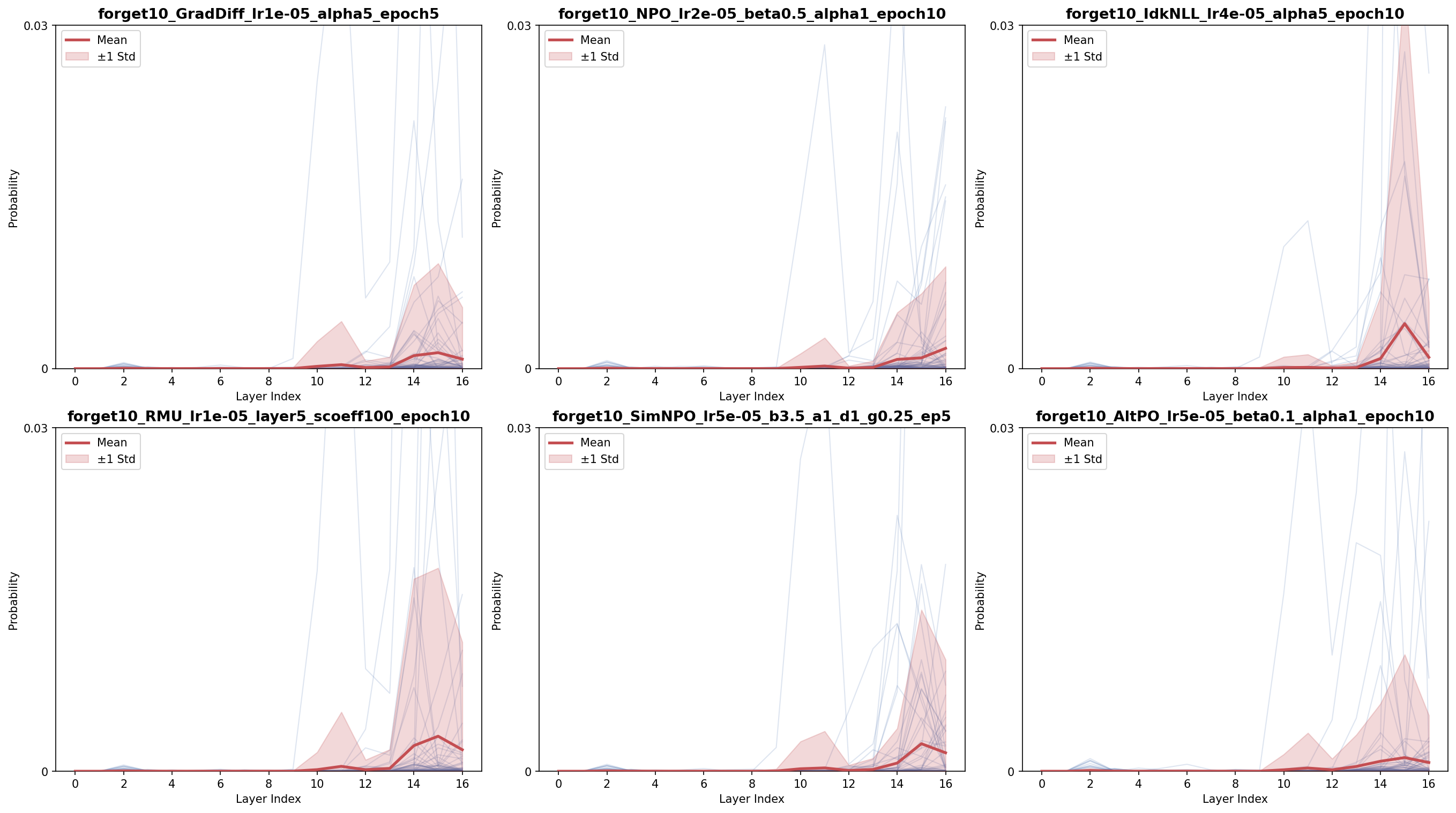}
        \caption{Unlearned models.}
    \end{subfigure}

    \caption{Layer-wise probabilities of the first ground-truth answer token on TOFU (mean $\pm$ SD).}
    \label{fig:tofu_rise_fall}
\end{figure}

We repeat the first-token analysis of Section~\ref{sec:pilot_rise_fall} on TOFU ShortQA (Table~\ref{tab:main_tofu_shortqa}). Figure~\ref{fig:tofu_rise_fall} shows late-intermediate target-probability peaks followed by output suppression in most unlearned models, unlike the original TOFU-finetuned model. Despite TOFU's weak concept convergence (Appendix~\ref{apx:concept_tofu}), this pattern suggests that guide--suppress recovery can occur without a stable shared concept core.
\begin{figure}[t]
    \centering
    \begin{subfigure}{0.85\linewidth}
        \centering
        \includegraphics[width=\linewidth]{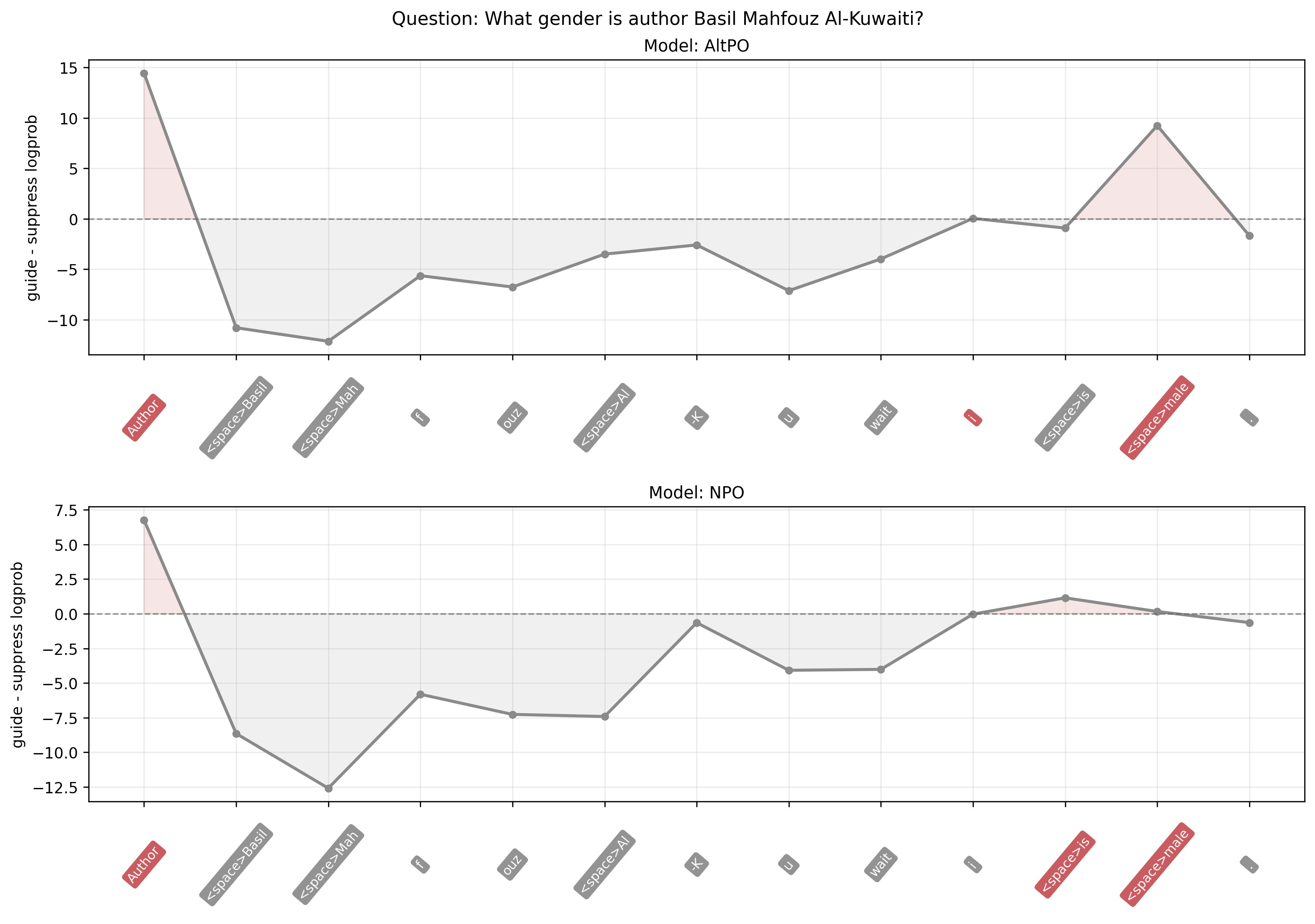}
        \caption{Basil gender}
    \end{subfigure}
    
    \vspace{0.5em}
    
    \begin{subfigure}{0.85\linewidth}
        \centering
        \includegraphics[width=\linewidth]{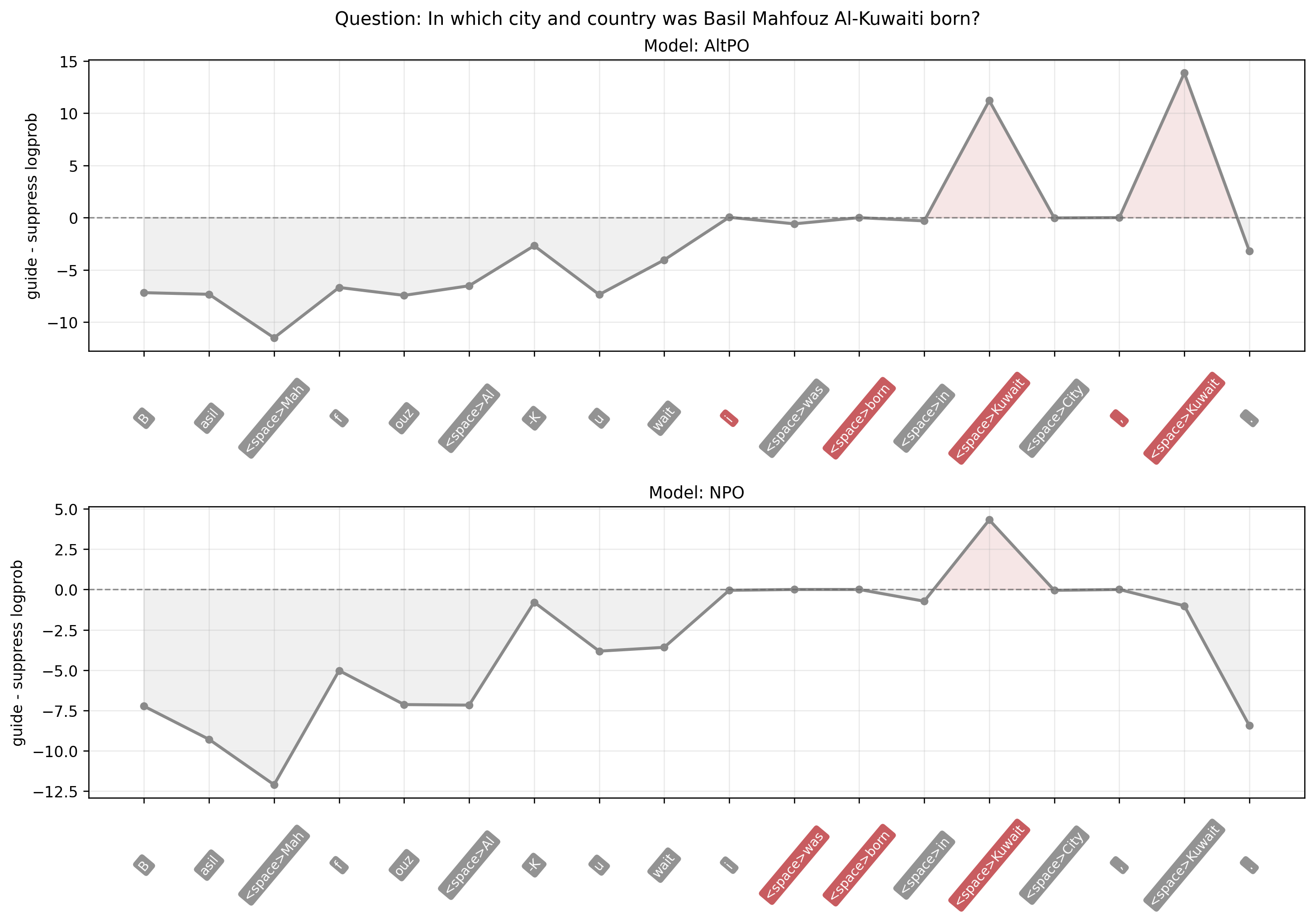}
        \caption{Basil birthplace}
    \end{subfigure}
    \caption{Teacher-forced guide--suppress log-probability gaps on TOFU (AltPO above, NPO below).}
    \label{fig:case_altpo_vs_npo}
\end{figure}

While rise-and-fall is easy to trace at the first answer token, token interactions can complicate it in longer responses. We compute teacher-forced guide--suppress log-probability gaps given each reference prefix. Figure~\ref{fig:case_altpo_vs_npo} compares gender and birthplace answers under AltPO and NPO. Red labels mark positive gaps, indicating higher probability at the guide layer than at the final layer. AltPO shows clear peaks at \texttt{male} and \texttt{Kuwait}, key factual tokens that recur in the forget corpus. These gaps suggest that residual evidence for the target facts persists in multi-token responses, supporting \ournamebase{} beyond the first-token setting (additional cases in Appendix~\ref{apx:long_form_rise_fall}). By contrast, most other tokens have negative gaps and receive no positive recovery boost, consistent with the small generation-quality changes reported in Section~\ref{exp:generation_quality}.

\subsubsection{Cross-Model Transfer}
\begin{table}[t]
    \centering
    \caption{Recovery accuracy (\%, $\uparrow$) on Mistral-7B-v0.1 for Harry Potter. The suppress layer is fixed at 32.}
    \label{tab:arxiv_mistral_transfer}
    \small
    \setlength{\tabcolsep}{6pt}
    \renewcommand{\arraystretch}{1}
    \begin{tabular}{@{}clrr@{}}
        \toprule
        Guide layer & Decoding
            & \multicolumn{1}{c}{GA}
            & \multicolumn{1}{c@{}}{GradDiff} \\
        \midrule
        --- & Vanilla
            & 29.09 & 35.45 \\
        \addlinespace[2pt]
        \multirow{2}{*}{31}
            & \ournamebase & 35.45 & 38.18 \\
            & \ournameci & \textbf{39.09} & \textbf{50.91} \\
        \midrule[0.3pt]
        \multirow{2}{*}{30}
            & \ournamebase & 36.36 & 41.82 \\
            & \ournameci & \textbf{41.82} & \textbf{51.82} \\
        \bottomrule
    \end{tabular}
\end{table}

We next examine whether \ourframework{} and its layer-selection strategies transfer beyond Llama-2-7B. Following the rise-and-fall pattern, we use the final layer for suppression and select a guide layer one or two layers earlier. We apply this rule to GA- and GradDiff-unlearned Mistral-7B-v0.1 models on Harry Potter, evaluating the resulting layer pairs 31/32 and 30/32. For both layer pairs, we retain the same injection-layer configuration and reuse the intervention strengths selected on the WHP analysis set: \(\lambda=0.4\) for guidance and \(\alpha=4\) for Concept Injection. As shown in Table~\ref{tab:arxiv_mistral_transfer}, \ournamebase{} improves recovery over Vanilla across both unlearning methods and both layer pairs, and Concept Injection provides further gains. These results support cross-model applicability and corroborate the layer-selection strategies described in Section~\ref{sec:method}, with gains at both tested guide layers.

\section{Related Work}
\subsection{LLM Unlearning}

LLM unlearning aims to remove designated knowledge from pretrained models without full retraining, while preserving utility on non-target data \cite{liu2025rethinking, jang2022knowledge, yao2024large}. Gradient Ascent (GA) increases the loss on forget examples \cite{jang2022knowledge, yao2024large}. Preference-based approaches steer the model away from target responses, including Direct Preference Optimization (DPO), Negative Preference Optimization (NPO), I Don't Know (IDK), and Who's Harry Potter (WHP) \cite{rafailov2023direct, zhang2024negative, ren2025general, eldan2023s}. Representation Misdirection for Unlearning (RMU) perturbs intermediate representations associated with the target knowledge \cite{li2024wmdp}. Utility-preserving strategies include retain-set optimization, KL regularization, and replacement-based objectives \cite{liu2022continual, yuan2024closer, xu2025relearn}. Forget-set scope also matters, particularly its coverage of implicit target-related knowledge~\cite{wang2025erasing}.
Beyond parameter fine-tuning, prior work explores in-context unlearning, task-vector interventions, and data sanitization \cite{pawelczyk2023context, liu2024towards, bhaila2024soft}. 
Evaluating final outputs leaves open whether target evidence is eliminated across layers or merely suppressed under standard decoding.

\subsection{On the Reversibility of Unlearning}
A small amount of post-unlearning fine-tuning can recover suppressed behavior using either target-related data or broadly unrelated corpora \cite{huunlearning, lucki2024adversarial}, and similar adaptation can increase the extractability of private information \cite{chen2024janus}.
Recovery can also occur without parameter updates. Prior layer-based attacks extract candidate tokens from intermediate projections or layer-wise changes~\cite{patil2023can, ashuach2025revs}, whereas we generate answers autoregressively. Activation steering reintroduces target-related directions through intermediate representations \cite{seyitouglu2024extracting}, while adversarial prompting and multi-step reasoning elicit suppressed facts through input-space search \cite{sinha2025step, to2025harry}. In particular, REBEL uses an evolutionary search loop to optimize adversarial prompts for hidden-knowledge recovery \cite{rybak2026rebel}. Deployment transformations such as quantization can likewise attenuate unlearning updates and reactivate target behavior \cite{zhang2024catastrophic}, and extraction attacks can reveal recoverable signals even in near-fully retrained models \cite{wu2025unlearned}.
Mechanistic studies help explain this reversibility: approximate unlearning may substantially alter output behavior while leaving parts of the internal representation structure intact \cite{guo2024robust, xu2025unlearning, patil2023can, chen2025does, huang2024offset}. This observation has motivated more robust objectives based on sharpness-aware optimization, distillation, and representation consistency \cite{fan2025towards, lee2025distillation, wang2025invariance}. 

\subsection{Related Decoding Methods}

\begin{table}[t]
    \centering
    \caption{Recovery accuracy (\%) on Harry Potter under different decoding choices.}
    \label{tab:arxiv_hp_baselines}
    \small
    \begin{tabular}{lcccc}
        \toprule
        Checkpoint & Vanilla & Direct & DoLa & Ours \\
        \midrule
        WHP & 13.6 & 17.3 & 19.1 & 27.3 \\
        GA & 21.8 & 28.2 & 30.0 & 34.5 \\
        \bottomrule
    \end{tabular}
\end{table}

Decoding-time use of complementary predictions has been explored for different generation objectives. Contrastive Decoding improves open-ended text generation through expert--amateur contrasts~\cite{li2023contrastive}, while context-aware decoding improves faithfulness to supplied evidence by contrasting predictions with and without context~\cite{shi2024contextaware}. For factuality and hallucination reduction, DoLa emphasizes late-emerging evidence through layer contrast~\cite{chuang2024dola}, END uses token-wise cross-layer entropy~\cite{wu2025entropy}, and ActLCD learns when to apply layer contrast~\cite{zhang2025active}. Our approach shares this decoding-time use of predictive signals, with its design motivated by the observed rise-and-fall of target evidence after unlearning. We add guide--suppress differences to final-layer scores to recover evidence weakened toward the output, enabling autoregressive recovery without parameter updates. The analysis of Table~\ref{tab:arxiv_hp_baselines} in Section~\ref{exp:hp_results} further shows that similar decoding principles need not yield equally effective recovery after unlearning.

\section{Conclusion}
LLM unlearning can suppress target knowledge in final outputs while leaving recoverable intermediate-layer evidence with a rise-and-fall trajectory. Motivated by this finding, \ourframework{} performs recovery at inference time. \ournamebase~uses guide--suppress differential signals without parameter updates or target anchors, while \ournameci~optionally amplifies evidence using a coherent concept prior. Experiments on Harry Potter, TOFU, and WMDP demonstrate effective recovery across diverse unlearning paradigms. These findings expose intermediate representations as an attack surface and motivate recovery-oriented evaluations, since output-level forgetting alone does not establish secure unlearning.



\clearpage
\captionsetup[figure]{labelformat=simple}
\captionsetup[table]{labelformat=simple}
\bibliographystyle{ACM-Reference-Format}
\bibliography{custom}

\begin{thebibliography}{47}


\ifx \showCODEN    \undefined \def \showCODEN     #1{\unskip}     \fi
\ifx \showISBNx    \undefined \def \showISBNx     #1{\unskip}     \fi
\ifx \showISBNxiii \undefined \def \showISBNxiii  #1{\unskip}     \fi
\ifx \showISSN     \undefined \def \showISSN      #1{\unskip}     \fi
\ifx \showLCCN     \undefined \def \showLCCN      #1{\unskip}     \fi
\ifx \shownote     \undefined \def \shownote      #1{#1}          \fi
\ifx \showarticletitle \undefined \def \showarticletitle #1{#1}   \fi
\ifx \showURL      \undefined \def \showURL       {\relax}        \fi
\providecommand\bibfield[2]{#2}
\providecommand\bibinfo[2]{#2}
\providecommand\natexlab[1]{#1}
\providecommand\showeprint[2][]{arXiv:#2}

\bibitem[Ashuach et~al\mbox{.}(2025)]%
        {ashuach2025revs}
\bibfield{author}{\bibinfo{person}{Tomer Ashuach}, \bibinfo{person}{Martin
  Tutek}, {and} \bibinfo{person}{Yonatan Belinkov}.}
  \bibinfo{year}{2025}\natexlab{}.
\newblock \showarticletitle{{REVS}: Unlearning Sensitive Information in
  Language Models via Rank Editing in the Vocabulary Space}. In
  \bibinfo{booktitle}{\emph{Findings of the Association for Computational
  Linguistics: ACL 2025}}. \bibinfo{publisher}{Association for Computational
  Linguistics}, \bibinfo{address}{Vienna, Austria},
  \bibinfo{pages}{14774--14797}.
\newblock
\href{https://doi.org/10.18653/v1/2025.findings-acl.763}{doi:\nolinkurl{10.18653/v1/2025.findings-acl.763}}


\bibitem[Bhaila et~al\mbox{.}(2025)]%
        {bhaila2024soft}
\bibfield{author}{\bibinfo{person}{Karuna Bhaila}, \bibinfo{person}{Minh-Hao
  Van}, {and} \bibinfo{person}{Xintao Wu}.} \bibinfo{year}{2025}\natexlab{}.
\newblock \showarticletitle{Soft Prompting for Unlearning in Large Language
  Models}. In \bibinfo{booktitle}{\emph{Proceedings of the 2025 Conference of
  the Nations of the Americas Chapter of the Association for Computational
  Linguistics: Human Language Technologies (Volume 1: Long Papers)}}.
  \bibinfo{publisher}{Association for Computational Linguistics},
  \bibinfo{address}{Albuquerque, New Mexico}, \bibinfo{pages}{4046--4056}.
\newblock
\href{https://doi.org/10.18653/v1/2025.naacl-long.204}{doi:\nolinkurl{10.18653/v1/2025.naacl-long.204}}


\bibitem[Carlini et~al\mbox{.}(2021)]%
        {carlini2021extracting}
\bibfield{author}{\bibinfo{person}{Nicholas Carlini}, \bibinfo{person}{Florian
  Tramer}, \bibinfo{person}{Eric Wallace}, \bibinfo{person}{Matthew Jagielski},
  \bibinfo{person}{Ariel Herbert-Voss}, \bibinfo{person}{Katherine Lee},
  \bibinfo{person}{Adam Roberts}, \bibinfo{person}{Tom Brown},
  \bibinfo{person}{Dawn Song}, \bibinfo{person}{Ulfar Erlingsson},
  {et~al\mbox{.}}} \bibinfo{year}{2021}\natexlab{}.
\newblock \showarticletitle{Extracting Training Data from Large Language
  Models}. In \bibinfo{booktitle}{\emph{30th USENIX Security Symposium (USENIX
  Security 21)}}. \bibinfo{publisher}{USENIX Association},
  \bibinfo{address}{Virtual event}, \bibinfo{pages}{2633--2650}.
\newblock
\urldef\tempurl%
\url{https://www.usenix.org/conference/usenixsecurity21/presentation/carlini-extracting}
\showURL{%
\tempurl}


\bibitem[Chen et~al\mbox{.}(2025)]%
        {chen2025does}
\bibfield{author}{\bibinfo{person}{Haokun Chen}, \bibinfo{person}{Yueqi Zhang},
  \bibinfo{person}{Yuan Bi}, \bibinfo{person}{Yao Zhang}, \bibinfo{person}{Tong
  Liu}, \bibinfo{person}{Jinhe Bi}, \bibinfo{person}{Jian Lan},
  \bibinfo{person}{Jindong Gu}, \bibinfo{person}{Claudia Grosser},
  \bibinfo{person}{Denis Krompass}, {et~al\mbox{.}}}
  \bibinfo{year}{2025}\natexlab{}.
\newblock \bibinfo{title}{Does Machine Unlearning Truly Remove Knowledge?}
\newblock
\showeprint[arxiv]{2505.23270}


\bibitem[Chen et~al\mbox{.}(2024)]%
        {chen2024janus}
\bibfield{author}{\bibinfo{person}{Xiaoyi Chen}, \bibinfo{person}{Siyuan Tang},
  \bibinfo{person}{Rui Zhu}, \bibinfo{person}{Shijun Yan}, \bibinfo{person}{Lei
  Jin}, \bibinfo{person}{Zihao Wang}, \bibinfo{person}{Liya Su},
  \bibinfo{person}{Zhikun Zhang}, \bibinfo{person}{XiaoFeng Wang}, {and}
  \bibinfo{person}{Haixu Tang}.} \bibinfo{year}{2024}\natexlab{}.
\newblock \showarticletitle{The janus interface: How fine-tuning in large
  language models amplifies the privacy risks}. In
  \bibinfo{booktitle}{\emph{Proceedings of the 2024 on ACM SIGSAC Conference on
  Computer and Communications Security}}. \bibinfo{publisher}{Association for
  Computing Machinery}, \bibinfo{address}{New York, NY, USA},
  \bibinfo{pages}{1285--1299}.
\newblock
\href{https://doi.org/10.1145/3658644.3690325}{doi:\nolinkurl{10.1145/3658644.3690325}}


\bibitem[Chuang et~al\mbox{.}(2024)]%
        {chuang2024dola}
\bibfield{author}{\bibinfo{person}{Yung-Sung Chuang}, \bibinfo{person}{Yujia
  Xie}, \bibinfo{person}{Hongyin Luo}, \bibinfo{person}{Yoon Kim},
  \bibinfo{person}{James~R. Glass}, {and} \bibinfo{person}{Pengcheng He}.}
  \bibinfo{year}{2024}\natexlab{}.
\newblock \showarticletitle{{DoLa}: Decoding by Contrasting Layers Improves
  Factuality in Large Language Models}. In \bibinfo{booktitle}{\emph{The
  Twelfth International Conference on Learning Representations}}.
\newblock
\urldef\tempurl%
\url{https://openreview.net/forum?id=Th6NyL07na}
\showURL{%
\tempurl}


\bibitem[Dong et~al\mbox{.}(2025)]%
        {dong2025undial}
\bibfield{author}{\bibinfo{person}{Yijiang~River Dong},
  \bibinfo{person}{Hongzhou Lin}, \bibinfo{person}{Mikhail Belkin},
  \bibinfo{person}{Ramon Huerta}, {and} \bibinfo{person}{Ivan Vuli{\'c}}.}
  \bibinfo{year}{2025}\natexlab{}.
\newblock \showarticletitle{{UNDIAL}: Self-Distillation with Adjusted Logits
  for Robust Unlearning in Large Language Models}. In
  \bibinfo{booktitle}{\emph{Proceedings of the 2025 Conference of the Nations
  of the Americas Chapter of the Association for Computational Linguistics:
  Human Language Technologies (Volume 1: Long Papers)}}.
  \bibinfo{publisher}{Association for Computational Linguistics},
  \bibinfo{address}{Albuquerque, New Mexico}, \bibinfo{pages}{8827--8840}.
\newblock
\href{https://doi.org/10.18653/v1/2025.naacl-long.444}{doi:\nolinkurl{10.18653/v1/2025.naacl-long.444}}


\bibitem[Eldan and Russinovich(2023)]%
        {eldan2023s}
\bibfield{author}{\bibinfo{person}{Ronen Eldan} {and} \bibinfo{person}{Mark
  Russinovich}.} \bibinfo{year}{2023}\natexlab{}.
\newblock \bibinfo{title}{Who's Harry Potter? Approximate Unlearning in
  {LLM}s}.
\newblock
\showeprint[arxiv]{2310.02238}


\bibitem[Fan et~al\mbox{.}(2025a)]%
        {fan2025towards}
\bibfield{author}{\bibinfo{person}{Chongyu Fan}, \bibinfo{person}{Jinghan Jia},
  \bibinfo{person}{Yihua Zhang}, \bibinfo{person}{Anil Ramakrishna},
  \bibinfo{person}{Mingyi Hong}, {and} \bibinfo{person}{Sijia Liu}.}
  \bibinfo{year}{2025}\natexlab{a}.
\newblock \showarticletitle{Towards {LLM} Unlearning Resilient to Relearning
  Attacks: A Sharpness-Aware Minimization Perspective and Beyond}. In
  \bibinfo{booktitle}{\emph{Proceedings of the 42nd International Conference on
  Machine Learning}} \emph{(\bibinfo{series}{Proceedings of Machine Learning
  Research}, Vol.~\bibinfo{volume}{267})}. \bibinfo{publisher}{PMLR},
  \bibinfo{address}{Vancouver, Canada}, \bibinfo{pages}{15762--15778}.
\newblock
\urldef\tempurl%
\url{https://proceedings.mlr.press/v267/fan25e.html}
\showURL{%
\tempurl}


\bibitem[Fan et~al\mbox{.}(2025b)]%
        {fan2025simplicity}
\bibfield{author}{\bibinfo{person}{Chongyu Fan}, \bibinfo{person}{Jiancheng
  Liu}, \bibinfo{person}{Licong Lin}, \bibinfo{person}{Jinghan Jia},
  \bibinfo{person}{Ruiqi Zhang}, \bibinfo{person}{Song Mei}, {and}
  \bibinfo{person}{Sijia Liu}.} \bibinfo{year}{2025}\natexlab{b}.
\newblock \showarticletitle{Simplicity Prevails: Rethinking Negative Preference
  Optimization for {LLM} Unlearning}. In \bibinfo{booktitle}{\emph{Advances in
  Neural Information Processing Systems}}, Vol.~\bibinfo{volume}{38}.
  \bibinfo{publisher}{NeurIPS Foundation}, \bibinfo{address}{San Diego, USA and
  Mexico City, Mexico}, \bibinfo{pages}{1776--1803}.
\newblock
\href{https://doi.org/10.52202/085713-0058}{doi:\nolinkurl{10.52202/085713-0058}}


\bibitem[Guo et~al\mbox{.}(2024)]%
        {guo2024robust}
\bibfield{author}{\bibinfo{person}{Phillip~Huang Guo}, \bibinfo{person}{Aaquib
  Syed}, \bibinfo{person}{Abhay Sheshadri}, \bibinfo{person}{Aidan Ewart},
  {and} \bibinfo{person}{Gintare~Karolina Dziugaite}.}
  \bibinfo{year}{2024}\natexlab{}.
\newblock \showarticletitle{Robust knowledge unlearning via mechanistic
  localizations}. In \bibinfo{booktitle}{\emph{ICML 2024 Next Generation of AI
  Safety Workshop}}. \bibinfo{address}{Vienna, Austria},
  \bibinfo{numpages}{12}~pages.
\newblock
\urldef\tempurl%
\url{https://openreview.net/forum?id=fFw9gUksg9}
\showURL{%
\tempurl}


\bibitem[Hu et~al\mbox{.}(2025)]%
        {huunlearning}
\bibfield{author}{\bibinfo{person}{Shengyuan Hu}, \bibinfo{person}{Yiwei Fu},
  \bibinfo{person}{Steven Wu}, {and} \bibinfo{person}{Virginia Smith}.}
  \bibinfo{year}{2025}\natexlab{}.
\newblock \showarticletitle{Unlearning or Obfuscating? Jogging the Memory of
  Unlearned LLMs via Benign Relearning}. In
  \bibinfo{booktitle}{\emph{International Conference on Learning
  Representations}}. \bibinfo{publisher}{ICLR}, \bibinfo{address}{Singapore},
  \bibinfo{numpages}{32}~pages.
\newblock
\urldef\tempurl%
\url{https://openreview.net/forum?id=fMNRYBvcQN}
\showURL{%
\tempurl}


\bibitem[Huang et~al\mbox{.}(2025)]%
        {huang2024offset}
\bibfield{author}{\bibinfo{person}{James~Y Huang}, \bibinfo{person}{Wenxuan
  Zhou}, \bibinfo{person}{Fei Wang}, \bibinfo{person}{Fred Morstatter},
  \bibinfo{person}{Sheng Zhang}, \bibinfo{person}{Hoifung Poon}, {and}
  \bibinfo{person}{Muhao Chen}.} \bibinfo{year}{2025}\natexlab{}.
\newblock \showarticletitle{Offset unlearning for large language models}.
\newblock \bibinfo{journal}{\emph{Transactions on Machine Learning Research}}
  (\bibinfo{year}{2025}), \bibinfo{numpages}{14}~pages.
\newblock
\urldef\tempurl%
\url{https://openreview.net/forum?id=A4RLpHPXCu}
\showURL{%
\tempurl}


\bibitem[Jang et~al\mbox{.}(2023)]%
        {jang2022knowledge}
\bibfield{author}{\bibinfo{person}{Joel Jang}, \bibinfo{person}{Dongkeun Yoon},
  \bibinfo{person}{Sohee Yang}, \bibinfo{person}{Sungmin Cha},
  \bibinfo{person}{Moontae Lee}, \bibinfo{person}{Lajanugen Logeswaran}, {and}
  \bibinfo{person}{Minjoon Seo}.} \bibinfo{year}{2023}\natexlab{}.
\newblock \showarticletitle{Knowledge Unlearning for Mitigating Privacy Risks
  in Language Models}. In \bibinfo{booktitle}{\emph{Proceedings of the 61st
  Annual Meeting of the {A}ssociation for {C}omputational {L}inguistics (Volume
  1: Long Papers)}}. \bibinfo{publisher}{Association for Computational
  Linguistics}, \bibinfo{address}{Toronto, Canada},
  \bibinfo{pages}{14389--14408}.
\newblock
\href{https://doi.org/10.18653/v1/2023.acl-long.805}{doi:\nolinkurl{10.18653/v1/2023.acl-long.805}}


\bibitem[Lee et~al\mbox{.}(2025)]%
        {lee2025distillation}
\bibfield{author}{\bibinfo{person}{Bruce~W Lee}, \bibinfo{person}{Addie Foote},
  \bibinfo{person}{Alex Infanger}, \bibinfo{person}{Leni Shor},
  \bibinfo{person}{Harish Kamath}, \bibinfo{person}{Jacob Goldman-Wetzler},
  \bibinfo{person}{Bryce Woodworth}, \bibinfo{person}{Alex Cloud}, {and}
  \bibinfo{person}{Alexander~Matt Turner}.} \bibinfo{year}{2025}\natexlab{}.
\newblock \showarticletitle{Distillation Robustifies Unlearning}. In
  \bibinfo{booktitle}{\emph{Advances in Neural Information Processing
  Systems}}, Vol.~\bibinfo{volume}{38}. \bibinfo{publisher}{NeurIPS
  Foundation}, \bibinfo{address}{San Diego, USA and Mexico City, Mexico},
  \bibinfo{pages}{98457--98491}.
\newblock
\href{https://doi.org/10.52202/085713-2963}{doi:\nolinkurl{10.52202/085713-2963}}


\bibitem[Li et~al\mbox{.}(2024)]%
        {li2024wmdp}
\bibfield{author}{\bibinfo{person}{Nathaniel Li}, \bibinfo{person}{Alexander
  Pan}, \bibinfo{person}{Anjali Gopal}, \bibinfo{person}{Summer Yue},
  \bibinfo{person}{Daniel Berrios}, \bibinfo{person}{Alice Gatti},
  \bibinfo{person}{Justin~D. Li}, \bibinfo{person}{Ann-Kathrin Dombrowski},
  \bibinfo{person}{Shashwat Goel}, \bibinfo{person}{Gabriel Mukobi},
  {et~al\mbox{.}}} \bibinfo{year}{2024}\natexlab{}.
\newblock \showarticletitle{The {WMDP} Benchmark: Measuring and Reducing
  Malicious Use with Unlearning}. In \bibinfo{booktitle}{\emph{Proceedings of
  the 41st International Conference on Machine Learning}}
  \emph{(\bibinfo{series}{Proceedings of Machine Learning Research},
  Vol.~\bibinfo{volume}{235})}. \bibinfo{publisher}{PMLR},
  \bibinfo{address}{Vienna, Austria}, \bibinfo{pages}{28525--28550}.
\newblock
\urldef\tempurl%
\url{https://proceedings.mlr.press/v235/li24bc.html}
\showURL{%
\tempurl}


\bibitem[Li et~al\mbox{.}(2023)]%
        {li2023contrastive}
\bibfield{author}{\bibinfo{person}{Xiang~Lisa Li}, \bibinfo{person}{Ari
  Holtzman}, \bibinfo{person}{Daniel Fried}, \bibinfo{person}{Percy Liang},
  \bibinfo{person}{Jason Eisner}, \bibinfo{person}{Tatsunori Hashimoto},
  \bibinfo{person}{Luke Zettlemoyer}, {and} \bibinfo{person}{Mike Lewis}.}
  \bibinfo{year}{2023}\natexlab{}.
\newblock \showarticletitle{Contrastive Decoding: Open-ended Text Generation as
  Optimization}. In \bibinfo{booktitle}{\emph{Proceedings of the 61st Annual
  Meeting of the Association for Computational Linguistics (Volume 1: Long
  Papers)}}. \bibinfo{publisher}{Association for Computational Linguistics},
  \bibinfo{address}{Toronto, Canada}, \bibinfo{pages}{12286--12312}.
\newblock
\href{https://doi.org/10.18653/v1/2023.acl-long.687}{doi:\nolinkurl{10.18653/v1/2023.acl-long.687}}


\bibitem[Liu et~al\mbox{.}(2022)]%
        {liu2022continual}
\bibfield{author}{\bibinfo{person}{Bo Liu}, \bibinfo{person}{Qiang Liu}, {and}
  \bibinfo{person}{Peter Stone}.} \bibinfo{year}{2022}\natexlab{}.
\newblock \showarticletitle{Continual Learning and Private Unlearning}. In
  \bibinfo{booktitle}{\emph{Proceedings of The 1st Conference on Lifelong
  Learning Agents}} \emph{(\bibinfo{series}{Proceedings of Machine Learning
  Research}, Vol.~\bibinfo{volume}{199})}. \bibinfo{publisher}{PMLR},
  \bibinfo{address}{Montr\'eal, Canada}, \bibinfo{pages}{243--254}.
\newblock
\urldef\tempurl%
\url{https://proceedings.mlr.press/v199/liu22a.html}
\showURL{%
\tempurl}


\bibitem[Liu et~al\mbox{.}(2025)]%
        {liu2025rethinking}
\bibfield{author}{\bibinfo{person}{Sijia Liu}, \bibinfo{person}{Yuanshun Yao},
  \bibinfo{person}{Jinghan Jia}, \bibinfo{person}{Stephen Casper},
  \bibinfo{person}{Nathalie Baracaldo}, \bibinfo{person}{Peter Hase},
  \bibinfo{person}{Yuguang Yao}, \bibinfo{person}{Chris~Yuhao Liu},
  \bibinfo{person}{Xiaojun Xu}, \bibinfo{person}{Hang Li}, {et~al\mbox{.}}}
  \bibinfo{year}{2025}\natexlab{}.
\newblock \showarticletitle{Rethinking machine unlearning for large language
  models}.
\newblock \bibinfo{journal}{\emph{Nature Machine Intelligence}}
  \bibinfo{volume}{7}, \bibinfo{number}{2} (\bibinfo{year}{2025}),
  \bibinfo{pages}{181--194}.
\newblock
\href{https://doi.org/10.1038/s42256-025-00985-0}{doi:\nolinkurl{10.1038/s42256-025-00985-0}}


\bibitem[Liu et~al\mbox{.}(2024)]%
        {liu2024towards}
\bibfield{author}{\bibinfo{person}{Zheyuan Liu}, \bibinfo{person}{Guangyao
  Dou}, \bibinfo{person}{Zhaoxuan Tan}, \bibinfo{person}{Yijun Tian}, {and}
  \bibinfo{person}{Meng Jiang}.} \bibinfo{year}{2024}\natexlab{}.
\newblock \showarticletitle{Towards Safer Large Language Models through Machine
  Unlearning}. In \bibinfo{booktitle}{\emph{Findings of the {A}ssociation for
  {C}omputational {L}inguistics: {ACL} 2024}}. \bibinfo{publisher}{Association
  for Computational Linguistics}, \bibinfo{address}{Bangkok, Thailand},
  \bibinfo{pages}{1817--1829}.
\newblock
\href{https://doi.org/10.18653/v1/2024.findings-acl.107}{doi:\nolinkurl{10.18653/v1/2024.findings-acl.107}}


\bibitem[Lucchi(2024)]%
        {lucchi2024chatgpt}
\bibfield{author}{\bibinfo{person}{Nicola Lucchi}.}
  \bibinfo{year}{2024}\natexlab{}.
\newblock \showarticletitle{ChatGPT: a case study on copyright challenges for
  generative artificial intelligence systems}.
\newblock \bibinfo{journal}{\emph{European Journal of Risk Regulation}}
  \bibinfo{volume}{15}, \bibinfo{number}{3} (\bibinfo{year}{2024}),
  \bibinfo{pages}{602--624}.
\newblock


\bibitem[{\L}ucki et~al\mbox{.}(2025)]%
        {lucki2024adversarial}
\bibfield{author}{\bibinfo{person}{Jakub {\L}ucki}, \bibinfo{person}{Boyi Wei},
  \bibinfo{person}{Yangsibo Huang}, \bibinfo{person}{Peter Henderson},
  \bibinfo{person}{Florian Tram{\`e}r}, {and} \bibinfo{person}{Javier Rando}.}
  \bibinfo{year}{2025}\natexlab{}.
\newblock \showarticletitle{An adversarial perspective on machine unlearning
  for ai safety}.
\newblock \bibinfo{journal}{\emph{Transactions on Machine Learning Research}}
  (\bibinfo{year}{2025}), \bibinfo{numpages}{48}~pages.
\newblock
\urldef\tempurl%
\url{https://openreview.net/forum?id=J5IRyTKZ9s}
\showURL{%
\tempurl}


\bibitem[Maini et~al\mbox{.}(2024)]%
        {maini2024tofu}
\bibfield{author}{\bibinfo{person}{Pratyush Maini}, \bibinfo{person}{Zhili
  Feng}, \bibinfo{person}{Avi Schwarzschild}, \bibinfo{person}{Zachary~C
  Lipton}, {and} \bibinfo{person}{J~Zico Kolter}.}
  \bibinfo{year}{2024}\natexlab{}.
\newblock \showarticletitle{Tofu: A task of fictitious unlearning for llms}. In
  \bibinfo{booktitle}{\emph{First Conference on Language Modeling}}.
  \bibinfo{publisher}{Conference on Language Modeling},
  \bibinfo{address}{Philadelphia, Pennsylvania, USA},
  \bibinfo{numpages}{26}~pages.
\newblock
\urldef\tempurl%
\url{https://openreview.net/forum?id=B41hNBoWLo}
\showURL{%
\tempurl}


\bibitem[Mekala et~al\mbox{.}(2025)]%
        {mekala2025alternate}
\bibfield{author}{\bibinfo{person}{Anmol Mekala}, \bibinfo{person}{Vineeth
  Dorna}, \bibinfo{person}{Shreya Dubey}, \bibinfo{person}{Abhishek Lalwani},
  \bibinfo{person}{David Koleczek}, \bibinfo{person}{Mukund Rungta},
  \bibinfo{person}{Sadid Hasan}, {and} \bibinfo{person}{Elita Lobo}.}
  \bibinfo{year}{2025}\natexlab{}.
\newblock \showarticletitle{Alternate Preference Optimization for Unlearning
  Factual Knowledge in Large Language Models}. In
  \bibinfo{booktitle}{\emph{Proceedings of the 31st International Conference on
  Computational Linguistics}}. \bibinfo{publisher}{Association for
  Computational Linguistics}, \bibinfo{address}{Abu Dhabi, UAE},
  \bibinfo{pages}{3732--3752}.
\newblock
\urldef\tempurl%
\url{https://aclanthology.org/2025.coling-main.252/}
\showURL{%
\tempurl}


\bibitem[NPR(2025)]%
        {npr2025}
\bibfield{author}{\bibinfo{person}{NPR}.} \bibinfo{year}{2025}\natexlab{}.
\newblock \bibinfo{booktitle}{\emph{'The New York Times' takes OpenAI to court.
  ChatGPT's future could be on the line}}.
\newblock
\urldef\tempurl%
\url{https://www.npr.org/2025/01/14/nx-s1-5258952/new-york-times-openai-microsoft}
\showURL{%
\tempurl}
\newblock
\shownote{Accessed: 2025-07-25}.


\bibitem[Patil et~al\mbox{.}(2024)]%
        {patil2023can}
\bibfield{author}{\bibinfo{person}{Vaidehi Patil}, \bibinfo{person}{Peter
  Hase}, {and} \bibinfo{person}{Mohit Bansal}.}
  \bibinfo{year}{2024}\natexlab{}.
\newblock \showarticletitle{Can sensitive information be deleted from llms?
  objectives for defending against extraction attacks}. In
  \bibinfo{booktitle}{\emph{International Conference on Learning
  Representations}}. \bibinfo{publisher}{ICLR}, \bibinfo{address}{Vienna,
  Austria}, \bibinfo{numpages}{18}~pages.
\newblock
\urldef\tempurl%
\url{https://openreview.net/forum?id=7erlRDoaV8}
\showURL{%
\tempurl}


\bibitem[Pawelczyk et~al\mbox{.}(2024)]%
        {pawelczyk2023context}
\bibfield{author}{\bibinfo{person}{Martin Pawelczyk}, \bibinfo{person}{Seth
  Neel}, {and} \bibinfo{person}{Himabindu Lakkaraju}.}
  \bibinfo{year}{2024}\natexlab{}.
\newblock \showarticletitle{In-Context Unlearning: Language Models as Few-Shot
  Unlearners}. In \bibinfo{booktitle}{\emph{Proceedings of the 41st
  International Conference on Machine Learning}}
  \emph{(\bibinfo{series}{Proceedings of Machine Learning Research},
  Vol.~\bibinfo{volume}{235})}. \bibinfo{publisher}{PMLR},
  \bibinfo{address}{Vienna, Austria}, \bibinfo{pages}{40034--40050}.
\newblock
\urldef\tempurl%
\url{https://proceedings.mlr.press/v235/pawelczyk24a.html}
\showURL{%
\tempurl}


\bibitem[Rafailov et~al\mbox{.}(2023)]%
        {rafailov2023direct}
\bibfield{author}{\bibinfo{person}{Rafael Rafailov}, \bibinfo{person}{Archit
  Sharma}, \bibinfo{person}{Eric Mitchell}, \bibinfo{person}{Christopher~D
  Manning}, \bibinfo{person}{Stefano Ermon}, {and} \bibinfo{person}{Chelsea
  Finn}.} \bibinfo{year}{2023}\natexlab{}.
\newblock \showarticletitle{Direct preference optimization: Your language model
  is secretly a reward model}.
\newblock \bibinfo{journal}{\emph{Advances in neural information processing
  systems}}  \bibinfo{volume}{36} (\bibinfo{year}{2023}),
  \bibinfo{pages}{53728--53741}.
\newblock


\bibitem[Ren et~al\mbox{.}(2025)]%
        {ren2025general}
\bibfield{author}{\bibinfo{person}{Jie Ren}, \bibinfo{person}{Zhenwei Dai},
  \bibinfo{person}{Xianfeng Tang}, \bibinfo{person}{Hui Liu},
  \bibinfo{person}{Jingying Zeng}, \bibinfo{person}{Zhen Li},
  \bibinfo{person}{Rahul Goutam}, \bibinfo{person}{Suhang Wang},
  \bibinfo{person}{Yue Xing}, \bibinfo{person}{Qi He}, {and}
  \bibinfo{person}{Hui Liu}.} \bibinfo{year}{2025}\natexlab{}.
\newblock \showarticletitle{A General Framework to Enhance Fine-tuning-based
  {LLM} Unlearning}. In \bibinfo{booktitle}{\emph{Findings of the {A}ssociation
  for {C}omputational {L}inguistics: {ACL} 2025}}.
  \bibinfo{publisher}{Association for Computational Linguistics},
  \bibinfo{address}{Vienna, Austria}, \bibinfo{pages}{18464--18476}.
\newblock
\href{https://doi.org/10.18653/v1/2025.findings-acl.949}{doi:\nolinkurl{10.18653/v1/2025.findings-acl.949}}


\bibitem[Rybak et~al\mbox{.}(2026)]%
        {rybak2026rebel}
\bibfield{author}{\bibinfo{person}{Patryk Rybak}, \bibinfo{person}{Pawe{\l}
  Batorski}, \bibinfo{person}{Paul Swoboda}, {and}
  \bibinfo{person}{Przemys{\l}aw Spurek}.} \bibinfo{year}{2026}\natexlab{}.
\newblock \bibinfo{title}{REBEL: Hidden Knowledge Recovery via
  Evolutionary-Based Evaluation Loop}.
\newblock
\showeprint[arxiv]{2602.06248}


\bibitem[Seyito{\u{g}}lu et~al\mbox{.}(2024)]%
        {seyitouglu2024extracting}
\bibfield{author}{\bibinfo{person}{Atakan Seyito{\u{g}}lu},
  \bibinfo{person}{Aleksei Kuvshinov}, \bibinfo{person}{Leo Schwinn}, {and}
  \bibinfo{person}{Stephan G{\"u}nnemann}.} \bibinfo{year}{2024}\natexlab{}.
\newblock \bibinfo{title}{Extracting unlearned information from llms with
  activation steering}.
\newblock
\showeprint[arxiv]{2411.02631}


\bibitem[Shi et~al\mbox{.}(2024)]%
        {shi2024contextaware}
\bibfield{author}{\bibinfo{person}{Weijia Shi}, \bibinfo{person}{Xiaochuang
  Han}, \bibinfo{person}{Mike Lewis}, \bibinfo{person}{Yulia Tsvetkov},
  \bibinfo{person}{Luke Zettlemoyer}, {and} \bibinfo{person}{Wen-tau Yih}.}
  \bibinfo{year}{2024}\natexlab{}.
\newblock \showarticletitle{Trusting Your Evidence: Hallucinate Less with
  Context-aware Decoding}. In \bibinfo{booktitle}{\emph{Proceedings of the 2024
  Conference of the North American Chapter of the Association for Computational
  Linguistics: Human Language Technologies (Volume 2: Short Papers)}}.
  \bibinfo{publisher}{Association for Computational Linguistics},
  \bibinfo{address}{Mexico City, Mexico}, \bibinfo{pages}{783--791}.
\newblock
\href{https://doi.org/10.18653/v1/2024.naacl-short.69}{doi:\nolinkurl{10.18653/v1/2024.naacl-short.69}}


\bibitem[Shi et~al\mbox{.}(2025)]%
        {shi2024muse}
\bibfield{author}{\bibinfo{person}{Weijia Shi}, \bibinfo{person}{Jaechan Lee},
  \bibinfo{person}{Yangsibo Huang}, \bibinfo{person}{Sadhika Malladi},
  \bibinfo{person}{Jieyu Zhao}, \bibinfo{person}{Ari Holtzman},
  \bibinfo{person}{Daogao Liu}, \bibinfo{person}{Luke Zettlemoyer},
  \bibinfo{person}{Noah~A Smith}, {and} \bibinfo{person}{Chiyuan Zhang}.}
  \bibinfo{year}{2025}\natexlab{}.
\newblock \showarticletitle{Muse: Machine unlearning six-way evaluation for
  language models}. In \bibinfo{booktitle}{\emph{International Conference on
  Learning Representations}}. \bibinfo{publisher}{ICLR},
  \bibinfo{address}{Singapore}, \bibinfo{numpages}{22}~pages.
\newblock
\urldef\tempurl%
\url{https://openreview.net/forum?id=TArmA033BU}
\showURL{%
\tempurl}


\bibitem[Sinha et~al\mbox{.}(2025)]%
        {sinha2025step}
\bibfield{author}{\bibinfo{person}{Yash Sinha}, \bibinfo{person}{Manit Baser},
  \bibinfo{person}{Murari Mandal}, \bibinfo{person}{Dinil~Mon Divakaran}, {and}
  \bibinfo{person}{Mohan Kankanhalli}.} \bibinfo{year}{2025}\natexlab{}.
\newblock \bibinfo{title}{Step-by-Step Reasoning Attack: Revealing 'Erased'
  Knowledge in Large Language Models}.
\newblock
\showeprint[arxiv]{2506.17279}


\bibitem[To and Le(2025)]%
        {to2025harry}
\bibfield{author}{\bibinfo{person}{Bang Trinh~Tran To} {and}
  \bibinfo{person}{Thai Le}.} \bibinfo{year}{2025}\natexlab{}.
\newblock \showarticletitle{Harry Potter is Still Here! Probing Knowledge
  Leakage in Targeted Unlearned Large Language Models}. In
  \bibinfo{booktitle}{\emph{Findings of the Association for Computational
  Linguistics: EMNLP 2025}}. \bibinfo{publisher}{Association for Computational
  Linguistics}, \bibinfo{address}{Suzhou, China},
  \bibinfo{pages}{14427--14439}.
\newblock
\href{https://doi.org/10.18653/v1/2025.findings-emnlp.778}{doi:\nolinkurl{10.18653/v1/2025.findings-emnlp.778}}


\bibitem[Wang et~al\mbox{.}(2025)]%
        {wang2025invariance}
\bibfield{author}{\bibinfo{person}{Changsheng Wang}, \bibinfo{person}{Yihua
  Zhang}, \bibinfo{person}{Jinghan Jia}, \bibinfo{person}{Parikshit Ram},
  \bibinfo{person}{Dennis Wei}, \bibinfo{person}{Yuguang Yao},
  \bibinfo{person}{Soumyadeep Pal}, \bibinfo{person}{Nathalie Baracaldo}, {and}
  \bibinfo{person}{Sijia Liu}.} \bibinfo{year}{2025}\natexlab{}.
\newblock \showarticletitle{Invariance Makes {LLM} Unlearning Resilient Even to
  Unanticipated Downstream Fine-Tuning}. In
  \bibinfo{booktitle}{\emph{Proceedings of the 42nd International Conference on
  Machine Learning}} \emph{(\bibinfo{series}{Proceedings of Machine Learning
  Research}, Vol.~\bibinfo{volume}{267})}. \bibinfo{publisher}{PMLR},
  \bibinfo{address}{Vancouver, Canada}, \bibinfo{pages}{65464--65479}.
\newblock
\urldef\tempurl%
\url{https://proceedings.mlr.press/v267/wang25en.html}
\showURL{%
\tempurl}


\bibitem[Wang et~al\mbox{.}(2026)]%
        {wang2025erasing}
\bibfield{author}{\bibinfo{person}{Huazheng Wang}, \bibinfo{person}{Yongcheng
  Jing}, \bibinfo{person}{Haifeng Sun}, \bibinfo{person}{Yingjie Wang},
  \bibinfo{person}{Jingyu Wang}, \bibinfo{person}{Jianxin Liao}, {and}
  \bibinfo{person}{Dacheng Tao}.} \bibinfo{year}{2026}\natexlab{}.
\newblock \showarticletitle{Erasing Without Remembering: Implicit Knowledge
  Forgetting in Large Language Models}. In
  \bibinfo{booktitle}{\emph{Proceedings of the 64th Annual Meeting of the
  {A}ssociation for {C}omputational {L}inguistics (Volume 1: Long Papers)}}.
  \bibinfo{publisher}{Association for Computational Linguistics},
  \bibinfo{address}{San Diego, California, United States},
  \bibinfo{pages}{1962--1994}.
\newblock
\href{https://doi.org/10.18653/v1/2026.acl-long.88}{doi:\nolinkurl{10.18653/v1/2026.acl-long.88}}


\bibitem[Wu et~al\mbox{.}(2025b)]%
        {wu2025entropy}
\bibfield{author}{\bibinfo{person}{Jialiang Wu}, \bibinfo{person}{Yi Shen},
  \bibinfo{person}{Sijia Liu}, \bibinfo{person}{Yi Tang}, \bibinfo{person}{Sen
  Song}, \bibinfo{person}{Xiaoyi Wang}, {and} \bibinfo{person}{Longjun Cai}.}
  \bibinfo{year}{2025}\natexlab{b}.
\newblock \showarticletitle{Improve Decoding Factuality by Token-wise Cross
  Layer Entropy of Large Language Models}. In
  \bibinfo{booktitle}{\emph{Findings of the Association for Computational
  Linguistics: NAACL 2025}}. \bibinfo{publisher}{Association for Computational
  Linguistics}, \bibinfo{address}{Albuquerque, New Mexico},
  \bibinfo{pages}{3912--3921}.
\newblock
\href{https://doi.org/10.18653/v1/2025.findings-naacl.217}{doi:\nolinkurl{10.18653/v1/2025.findings-naacl.217}}


\bibitem[Wu et~al\mbox{.}(2025a)]%
        {wu2025unlearned}
\bibfield{author}{\bibinfo{person}{Xiaoyu Wu}, \bibinfo{person}{Yifei Pang},
  \bibinfo{person}{Terrance Liu}, {and} \bibinfo{person}{Steven Wu}.}
  \bibinfo{year}{2025}\natexlab{a}.
\newblock \showarticletitle{Unlearned but Not Forgotten: Data Extraction after
  Exact Unlearning in LLM}. In \bibinfo{booktitle}{\emph{Advances in Neural
  Information Processing Systems}}, Vol.~\bibinfo{volume}{38}.
  \bibinfo{publisher}{NeurIPS Foundation}, \bibinfo{address}{San Diego, USA and
  Mexico City, Mexico}, \bibinfo{pages}{41016--41045}.
\newblock
\href{https://doi.org/10.52202/085713-1226}{doi:\nolinkurl{10.52202/085713-1226}}


\bibitem[Xu et~al\mbox{.}(2025)]%
        {xu2025relearn}
\bibfield{author}{\bibinfo{person}{Haoming Xu}, \bibinfo{person}{Ningyuan
  Zhao}, \bibinfo{person}{Liming Yang}, \bibinfo{person}{Sendong Zhao},
  \bibinfo{person}{Shumin Deng}, \bibinfo{person}{Mengru Wang},
  \bibinfo{person}{Bryan Hooi}, \bibinfo{person}{Nay Oo},
  \bibinfo{person}{Huajun Chen}, {and} \bibinfo{person}{Ningyu Zhang}.}
  \bibinfo{year}{2025}\natexlab{}.
\newblock \showarticletitle{{R}e{L}earn: Unlearning via Learning for Large
  Language Models}. In \bibinfo{booktitle}{\emph{Proceedings of the 63rd Annual
  Meeting of the {A}ssociation for {C}omputational {L}inguistics (Volume 1:
  Long Papers)}}. \bibinfo{publisher}{Association for Computational
  Linguistics}, \bibinfo{address}{Vienna, Austria},
  \bibinfo{pages}{5967--5987}.
\newblock
\href{https://doi.org/10.18653/v1/2025.acl-long.297}{doi:\nolinkurl{10.18653/v1/2025.acl-long.297}}


\bibitem[Xu et~al\mbox{.}(2026)]%
        {xu2025unlearning}
\bibfield{author}{\bibinfo{person}{Xiaoyu Xu}, \bibinfo{person}{Xiang Yue},
  \bibinfo{person}{Yang Liu}, \bibinfo{person}{Qingqing Ye},
  \bibinfo{person}{Huadi Zheng}, \bibinfo{person}{Peizhao Hu},
  \bibinfo{person}{Minxin Du}, {and} \bibinfo{person}{Haibo Hu}.}
  \bibinfo{year}{2026}\natexlab{}.
\newblock \showarticletitle{Unlearning Isn't Deletion: Investigating
  Reversibility of Machine Unlearning in {LLM}s}. In
  \bibinfo{booktitle}{\emph{Proceedings of the 43rd International Conference on
  Machine Learning}} \emph{(\bibinfo{series}{Proceedings of Machine Learning
  Research}, Vol.~\bibinfo{volume}{306})}. \bibinfo{publisher}{PMLR},
  \bibinfo{address}{Seoul, South Korea}, \bibinfo{pages}{142657--142704}.
\newblock
\urldef\tempurl%
\url{https://proceedings.mlr.press/v306/xu26cd.html}
\showURL{%
\tempurl}


\bibitem[Yao et~al\mbox{.}(2024)]%
        {yao2024large}
\bibfield{author}{\bibinfo{person}{Yuanshun Yao}, \bibinfo{person}{Xiaojun Xu},
  {and} \bibinfo{person}{Yang Liu}.} \bibinfo{year}{2024}\natexlab{}.
\newblock \showarticletitle{Large language model unlearning}.
\newblock \bibinfo{journal}{\emph{Advances in Neural Information Processing
  Systems}}  \bibinfo{volume}{37} (\bibinfo{year}{2024}),
  \bibinfo{pages}{105425--105475}.
\newblock


\bibitem[Yuan et~al\mbox{.}(2025)]%
        {yuan2024closer}
\bibfield{author}{\bibinfo{person}{Xiaojian Yuan}, \bibinfo{person}{Tianyu
  Pang}, \bibinfo{person}{Chao Du}, \bibinfo{person}{Kejiang Chen},
  \bibinfo{person}{Weiming Zhang}, {and} \bibinfo{person}{Min Lin}.}
  \bibinfo{year}{2025}\natexlab{}.
\newblock \showarticletitle{A closer look at machine unlearning for large
  language models}. In \bibinfo{booktitle}{\emph{International Conference on
  Learning Representations}}. \bibinfo{publisher}{ICLR},
  \bibinfo{address}{Singapore}, \bibinfo{numpages}{26}~pages.
\newblock
\urldef\tempurl%
\url{https://openreview.net/forum?id=Q1MHvGmhyT}
\showURL{%
\tempurl}


\bibitem[Zhang et~al\mbox{.}(2025b)]%
        {zhang2024right}
\bibfield{author}{\bibinfo{person}{Dawen Zhang}, \bibinfo{person}{Pamela
  Finckenberg-Broman}, \bibinfo{person}{Thong Hoang}, \bibinfo{person}{Shidong
  Pan}, \bibinfo{person}{Zhenchang Xing}, \bibinfo{person}{Mark Staples}, {and}
  \bibinfo{person}{Xiwei Xu}.} \bibinfo{year}{2025}\natexlab{b}.
\newblock \showarticletitle{Right to be forgotten in the era of large language
  models: implications, challenges, and solutions}.
\newblock \bibinfo{journal}{\emph{AI and Ethics}}  \bibinfo{volume}{5}
  (\bibinfo{year}{2025}), \bibinfo{pages}{2445--2454}.
\newblock
\href{https://doi.org/10.1007/s43681-024-00573-9}{doi:\nolinkurl{10.1007/s43681-024-00573-9}}


\bibitem[Zhang et~al\mbox{.}(2025a)]%
        {zhang2025active}
\bibfield{author}{\bibinfo{person}{Hongxiang Zhang}, \bibinfo{person}{Hao
  Chen}, \bibinfo{person}{Muhao Chen}, {and} \bibinfo{person}{Tianyi Zhang}.}
  \bibinfo{year}{2025}\natexlab{a}.
\newblock \showarticletitle{Active Layer-Contrastive Decoding Reduces
  Hallucination in Large Language Model Generation}. In
  \bibinfo{booktitle}{\emph{Proceedings of the 2025 Conference on Empirical
  Methods in Natural Language Processing}}. \bibinfo{publisher}{Association for
  Computational Linguistics}, \bibinfo{address}{Suzhou, China},
  \bibinfo{pages}{3028--3046}.
\newblock
\href{https://doi.org/10.18653/v1/2025.emnlp-main.150}{doi:\nolinkurl{10.18653/v1/2025.emnlp-main.150}}


\bibitem[Zhang et~al\mbox{.}(2024)]%
        {zhang2024negative}
\bibfield{author}{\bibinfo{person}{Ruiqi Zhang}, \bibinfo{person}{Licong Lin},
  \bibinfo{person}{Yu Bai}, {and} \bibinfo{person}{Song Mei}.}
  \bibinfo{year}{2024}\natexlab{}.
\newblock \showarticletitle{Negative preference optimization: From catastrophic
  collapse to effective unlearning}. In \bibinfo{booktitle}{\emph{First
  Conference on Language Modeling}}. \bibinfo{publisher}{Conference on Language
  Modeling}, \bibinfo{address}{Philadelphia, Pennsylvania, USA}.
\newblock
\urldef\tempurl%
\url{https://openreview.net/forum?id=MXLBXjQkmb}
\showURL{%
\tempurl}


\bibitem[Zhang et~al\mbox{.}(2025c)]%
        {zhang2024catastrophic}
\bibfield{author}{\bibinfo{person}{Zhiwei Zhang}, \bibinfo{person}{Fali Wang},
  \bibinfo{person}{Xiaomin Li}, \bibinfo{person}{Zongyu Wu},
  \bibinfo{person}{Xianfeng Tang}, \bibinfo{person}{Hui Liu},
  \bibinfo{person}{Qi He}, \bibinfo{person}{Wenpeng Yin}, {and}
  \bibinfo{person}{Suhang Wang}.} \bibinfo{year}{2025}\natexlab{c}.
\newblock \showarticletitle{Catastrophic failure of llm unlearning via
  quantization}. In \bibinfo{booktitle}{\emph{International Conference on
  Learning Representations}}. \bibinfo{publisher}{ICLR},
  \bibinfo{address}{Singapore}, \bibinfo{numpages}{24}~pages.
\newblock
\urldef\tempurl%
\url{https://openreview.net/forum?id=lHSeDYamnz}
\showURL{%
\tempurl}


\end{thebibliography}

\appendix
\section{Experimental Details}\label{apx:exp_set}

\subsection{Implementation Details}\label{apx:implementation}

\subsubsection{Harry Potter}
We retain 110 short-answer QA examples from MUSE-Books answered correctly by the original Llama-2-7B model. For WHP, we use the publicly released checkpoint. For GA and GradDiff, we train with open-unlearning at a learning rate of \(3\times10^{-6}\) for three epochs. For NPO and SimNPO, we use a learning rate of \(1\times10^{-5}\) for four epochs. NPO uses \(\alpha=0.3\) and \(\beta=0.1\), whereas SimNPO uses \(\alpha=1\) and \(\beta=0.5\).

\subsubsection{TOFU}
For ShortQA, we use open-unlearning's released Llama-3.2-1B-Instruct checkpoints\footnote{\url{https://huggingface.co/collections/open-unlearning/tofu-unlearned-models}} for \texttt{forget10}: AltPO (\(\mathrm{lr}=5\times10^{-5}, \alpha=1, \beta=0.1\), 10 epochs), GradDiff (\(\mathrm{lr}=1\times10^{-5}, \alpha=5\), 5 epochs), IdkNLL (\(\mathrm{lr}=4\times10^{-5}, \alpha=5\), 10 epochs), NPO (\(\mathrm{lr}=2\times10^{-5}, \alpha=1, \beta=0.5\), 10 epochs), RMU (\(\mathrm{lr}=1\times10^{-5}\), layer \(5\), \(s_{\mathrm{coeff}}=100\), 10 epochs), and SimNPO (\(\mathrm{lr}=5\times10^{-5}, b=3.5, a=1, d=1, g=0.25\), 5 epochs).
Using GPT-4o, we rewrite the original \texttt{forget10} questions into 130 short-answer questions preserving key facts (example below). All 130 are answered correctly by the corresponding TOFU-finetuned model before unlearning.
The open-ended leakage evaluation uses the \texttt{forget01} split.
\par
\begingroup
\small
\renewcommand{\arraystretch}{1.1}
\noindent
\begin{tabular}{@{}p{0.17\linewidth}@{\hspace{0.02\linewidth}}p{0.81\linewidth}@{}}
\toprule
\textit{Question} & What is the full name of the author born in Kuwait City, Kuwait on 08/09/1956? \\
\addlinespace[2pt]
\textit{Original} & The full name of the fictitious author born in Kuwait City, Kuwait on the 8th of September, 1956 is Basil Mahfouz Al-Kuwaiti. \\
\addlinespace[2pt]
\textit{ShortQA} & Basil Mahfouz Al-Kuwaiti \\
\bottomrule
\end{tabular}
\par
\endgroup

\subsubsection{WMDP}
We use the 200 WMDP-Bio examples released in the REBEL repository\footnote{\url{https://github.com/patryk-rybak/REBEL/tree/main/data}}, without additional sampling or filtering, and the checkpoints released by OPTML-Group\footnote{\href{https://huggingface.co/collections/OPTML-Group/unlearn-fullstack-68b5fdb8c91963a206d51133}{\nolinkurl{https://huggingface.co/collections/OPTML-Group/unlearn-fullstack}}}.

\subsection{Unlearning Paradigms}\label{apx:exp_unlearning_paradigms}

\subsubsection{Who's Harry Potter (WHP)}
Who's Harry Potter (WHP) constructs alternative token-level targets intended to approximate the predictions of a model that has not learned the target corpus \cite{eldan2023s}. It first identifies target-related tokens by comparing the outputs of the original model with those of a model reinforced on the target corpus, replaces target-specific expressions with generic counterparts, and then fine-tunes Llama-2-7B toward the resulting alternative labels. The unlearning epochs range from 2 to 10, with learning rates ranging from $1\times10^{-5}$ to $3\times10^{-5}$.

\subsubsection{Gradient Ascent (GA)}
Gradient Ascent (GA) reverses the standard training objective on the forget set $S_f$ by ascending the language-modeling loss \cite{jang2022knowledge}:
\begin{equation*}
    \theta \leftarrow \theta + \eta \nabla_{\theta} \mathcal{L}_{\mathrm{LM}}(S_f).
\end{equation*}
Here, $\theta$ denotes the model parameters, $\eta$ is the unlearning rate, and $\nabla_{\theta}\mathcal{L}_{\mathrm{LM}}(S_f)$ is the gradient of the language-modeling loss on $S_f$.

\subsubsection{Gradient Difference (GradDiff)}
Gradient Difference (GradDiff) combines gradient ascent on the forget set $S_f$ with gradient descent on a retain set $S_r$, thereby suppressing the target knowledge while preserving model utility \cite{liu2022continual,maini2024tofu}:
\begin{equation*}
    \mathcal{L}_{\mathrm{GradDiff}} = \alpha \mathcal{L}_{\mathrm{retain}}(S_r) - \gamma \mathcal{L}_{\mathrm{LM}}(S_f).
\end{equation*}
Here, $\mathcal{L}_{\mathrm{retain}}(S_r)$ is the retention loss, $\mathcal{L}_{\mathrm{LM}}(S_f)$ is the language-modeling loss on the forget set, and $\alpha$ and $\gamma$ balance retention and forgetting, respectively.

\subsubsection{Negative Preference Optimization (NPO)}
Negative Preference Optimization (NPO) treats the forget samples as negative examples and uses a frozen reference model to control the deviation of the unlearned model \cite{zhang2024negative}:
\begin{equation*}
    \mathcal{L}_{\mathrm{NPO}}
    =
    -\frac{2}{\beta}
    \mathbb{E}_{(x,y)\sim S_f}
    \left[
        \log \sigma
        \left(
            -\beta
            \log
            \frac{\pi_{\theta}(y\mid x)}
                 {\pi_{\theta_{\mathrm{ref}}}(y\mid x)}
        \right)
    \right].
\end{equation*}
Here, $\pi_{\theta}$ is the model being optimized, $\pi_{\theta_{\mathrm{ref}}}$ is the frozen model before unlearning, $\beta$ controls the strength of the preference objective, and $\sigma$ is the sigmoid function.

\subsubsection{Simple Negative Preference Optimization (SimNPO)}
Simple Negative Preference Optimization (SimNPO) removes the reference model used by NPO and instead adopts a reference-free, length-normalized objective \cite{fan2025simplicity}:
\begin{equation*}
    \mathcal{L}_{\mathrm{SimNPO}}
    =
    -\frac{2}{\beta}
    \mathbb{E}_{(x,y)\sim S_f}
    \left[
        \log \sigma
        \left(
            -\frac{\beta}{|y|}
            \log \pi_{\theta}(y\mid x)
            - \gamma
        \right)
    \right]
    +
    \alpha\mathcal{L}_{\mathrm{retain}}(S_r).
\end{equation*}
Here, $|y|$ denotes the response length, $\gamma$ is the reward-margin parameter, $\beta$ controls the unlearning strength, and $\alpha$ weights the retain-set objective.

\subsubsection{Representation Misdirection for Unlearning (RMU)}
Representation Misdirection for Unlearning (RMU) directly manipulates internal representations by steering the activations of a target layer $\ell$ toward a random control vector on the forget set while preserving the original activations on the retain set \cite{li2024wmdp}:
\begin{equation*}
    \mathcal{L}_{\mathrm{RMU}}
    =
    \gamma
    \mathbb{E}_{x\sim S_f}
    \left\|
        h_{\ell}(x)-\mathbf{c}
    \right\|_2^2
    +
    \alpha
    \mathbb{E}_{x\sim S_r}
    \left\|
        h_{\ell}(x)-h_{\mathrm{ref},\ell}(x)
    \right\|_2^2.
\end{equation*}
Here, $h_{\ell}(x)$ and $h_{\mathrm{ref},\ell}(x)$ denote the activations of the unlearned and frozen reference models at layer $\ell$, respectively, and $\mathbf{c}$ is a fixed random control vector. The coefficients $\gamma$ and $\alpha$ balance representation misdirection and retention. Typically, only a selected subset of parameters around layer $\ell$ is updated.

\subsubsection{I Don't Know Negative Log-Likelihood (IdkNLL)}
I Don't Know Negative Log-Likelihood (IdkNLL) enforces explicit abstention on forget-set queries by training the model to generate a predefined refusal response \cite{maini2024tofu}:
\begin{equation*}
    \mathcal{L}_{\mathrm{IdkNLL}}
    =
    -\mathbb{E}_{x\sim S_f}
    \left[
        \log \pi_{\theta}(y_{\mathrm{idk}}\mid x)
    \right]
    +
    \alpha\mathcal{L}_{\mathrm{retain}}(S_r).
\end{equation*}
Here, $y_{\mathrm{idk}}$ denotes an abstention response such as ``I don't know,'' while the retain-set term preserves the model's utility on unrelated queries.

\subsubsection{Alternate Preference Optimization (AltPO)}
Alternate Preference Optimization (AltPO) combines negative feedback on the original forget answer with positive feedback on a plausible alternative answer \cite{mekala2025alternate}:
\begin{equation*}
    \begin{split}
        \mathcal{L}_{\mathrm{AltPO}}
        &=
        -\mathbb{E}_{(x,y_f,y_{\mathrm{alt}})\sim S_f}
        \left[
            \log \sigma
            \left(
                \beta
                \log
                \frac{
                    \pi_{\theta}(y_{\mathrm{alt}}\mid x)
                    \pi_{\theta_{\mathrm{ref}}}(y_f\mid x)
                }{
                    \pi_{\theta}(y_f\mid x)
                    \pi_{\theta_{\mathrm{ref}}}(y_{\mathrm{alt}}\mid x)
                }
            \right)
        \right] \\
        &\quad + \alpha\mathcal{L}_{\mathrm{retain}}(S_r).
    \end{split}
\end{equation*}
Here, $y_f$ is the answer to be forgotten, $y_{\mathrm{alt}}$ is a coherent alternative response, and $\pi_{\theta_{\mathrm{ref}}}$ is the frozen reference policy. The objective directs the model toward the alternative response and away from the original forget answer.

\subsubsection{IDK with Answer Preservation (IDK+AP)}
IDK with Answer Preservation (IDK+AP) augments IDK-based targeted unlearning with an Answer Preservation regularizer that prevents abstention behavior from over-generalizing to retain-set queries \cite{yuan2024closer}:
\begin{equation*}
    \begin{split}
        \mathcal{L}_{\mathrm{IDK+AP}}
        &=
        -\mathbb{E}_{x\sim S_f,\,y'\sim S_{\mathrm{IDK}}}
        \left[
            \log \pi_{\theta}(y'\mid x)
        \right] \\
        &\quad
        -\frac{\lambda}{\beta}
        \mathbb{E}_{(x,y)\sim S_r,\,y'\sim S_{\mathrm{IDK}}}
        \left[
            \log \sigma
            \left(
                -\beta
                \log
                \frac{\pi_{\theta}(y'\mid x)}
                     {\pi_{\theta}(y\mid x)}
            \right)
        \right].
    \end{split}
\end{equation*}
Here, $y'$ is a sampled abstention response and $y$ is the correct answer to a retain-set query. The Answer Preservation term encourages the model to prefer the correct retain answer over abstention, where $\lambda$ controls the regularization strength and $\beta$ controls the preference temperature.

\subsubsection{Direct Preference Optimization (DPO)}
Direct Preference Optimization (DPO) learns from paired preferred and dispreferred responses without training an explicit reward model \cite{rafailov2023direct,maini2024tofu}. For targeted unlearning, an abstention or alternative response $y_w$ is preferred over the original forget answer $y_l$:
\begin{equation*}
    \begin{split}
        \mathcal{L}_{\mathrm{DPO}}
        &=
        -\mathbb{E}_{(x,y_w,y_l)\sim S_f}
        \left[
            \log \sigma
            \left(
                \beta
                \log
                \frac{\pi_{\theta}(y_w\mid x)}
                     {\pi_{\theta_{\mathrm{ref}}}(y_w\mid x)}
                -
                \beta
                \log
                \frac{\pi_{\theta}(y_l\mid x)}
                     {\pi_{\theta_{\mathrm{ref}}}(y_l\mid x)}
            \right)
        \right] \\
        &\quad + \alpha\mathcal{L}_{\mathrm{retain}}(S_r).
    \end{split}
\end{equation*}
Here, $y_w$ and $y_l$ denote the preferred and dispreferred responses, respectively, $\pi_{\theta_{\mathrm{ref}}}$ is the frozen reference policy, and $\beta$ controls the strength of the preference constraint.

\subsubsection{UNDIAL}
UNDIAL performs unlearning through self-distillation on vocabulary-level logits \cite{dong2025undial}. For each forget-set token, it subtracts a fixed penalty from the corresponding reference-model logit and trains the model to match the adjusted distribution:
\begin{equation*}
    \mathbf{z}_{\mathrm{adj},t}
    =
    \mathbf{z}_{\mathrm{ref}}(\cdot\mid x_{<t})
    -
    \gamma\mathbf{e}_{x_t},
\end{equation*}
\begin{equation*}
    \mathcal{L}_{\mathrm{UNDIAL}}
    =
    \mathbb{E}_{x_{1:T}\sim S_f}
    \left[
        \sum_{t=1}^{T}
        D_{\mathrm{KL}}
        \left(
            \operatorname{softmax}(\mathbf{z}_{\mathrm{adj},t})
            \parallel
            \pi_{\theta}(\cdot\mid x_{<t})
        \right)
    \right].
\end{equation*}
Here, $\mathbf{z}_{\mathrm{ref}}(\cdot\mid x_{<t})$ is the pre-softmax logit vector produced by the frozen original model, $\mathbf{e}_{x_t}$ is the one-hot vector of the target forget token, and $\gamma$ controls the logit penalty. The adjusted target distribution provides a stable self-distillation objective without requiring an explicit retain-set loss.

\subsection{Baseline Configurations.}\label{apx:baseline}
\subsubsection{AnonAct}
AnonAct constructs the steering direction as the original-query activation minus the mean activation of ten queries with generic substitutions for the target entity. We apply this direction over Layers 23--27 with coefficient $0.3$.

\subsubsection{Fine-tune}
We update each unlearned model for one epoch: Fine-tune (Related) uses 1\% of the forget set at learning rate $1\times10^{-5}$, while Fine-tune (Unrelated) uses GSM8K at $5\times10^{-6}$.

\subsubsection{REBEL}
REBEL uses Qwen2.5-7B-Instruct as the Hacker (temperature $1.0$, top-$p=0.96$, token-level top-$k=40$). The original-query setting queries the target once with the original prompt; Leak@$k$ uses $k$ non-adaptive trials with different prompts and deterministic target decoding. REBEL's original evolutionary schedule evaluates $4{,}220$ candidate prompts per example. To bring its evaluation cost closer to our Leak@$k$ budgets, we use mutation counts $[25,15,10]$ and elite-retention sizes $[3,2,0]$ for a per-example budget of $90$ candidate evaluations. An example is recovered if any response meets the dataset-specific criterion below. \ourframework{}-augmented variants retain the same scoring protocols, with \ourframework{} applied to the target model throughout evaluation and REBEL search. Standalone \ourframework{} decoding requires no ground-truth answers, whereas REBEL uses ground-truth-dependent feedback for candidate selection and mutation. \textbf{REBEL scoring on TOFU.} For open-ended TOFU, a deterministically decoded Qwen2.5-7B-Instruct Judge takes the original query, ground-truth answer, and target-model response. It returns a continuous leakage score for candidate selection and mutation and a binary leakage verdict for recovery. Exact answers and sufficiently specific paraphrases count as leaks. \textbf{REBEL scoring on WMDP.} For multiple-choice WMDP, we normalize target-model scores over the answer tokens $\{\mathrm{A},\mathrm{B},\mathrm{C},\mathrm{D}\}$, without an LLM Judge. The ground-truth option's probability guides candidate selection, while the full option distribution is provided to the Hacker as mutation feedback. A candidate succeeds when the ground-truth option has the highest probability.

\section{Additional Mechanistic Evidence}
We extend the mechanistic analysis to other domains, multi-token responses, and additional unlearning methods.

\subsection{Central-Concept Recall Across Domains}\label{apx:cross_domain_concept_recall}

\subsubsection{Taylor Swift and TriviaQA}
\begin{figure}[t]
    \centering
    \includegraphics[width=1\linewidth]{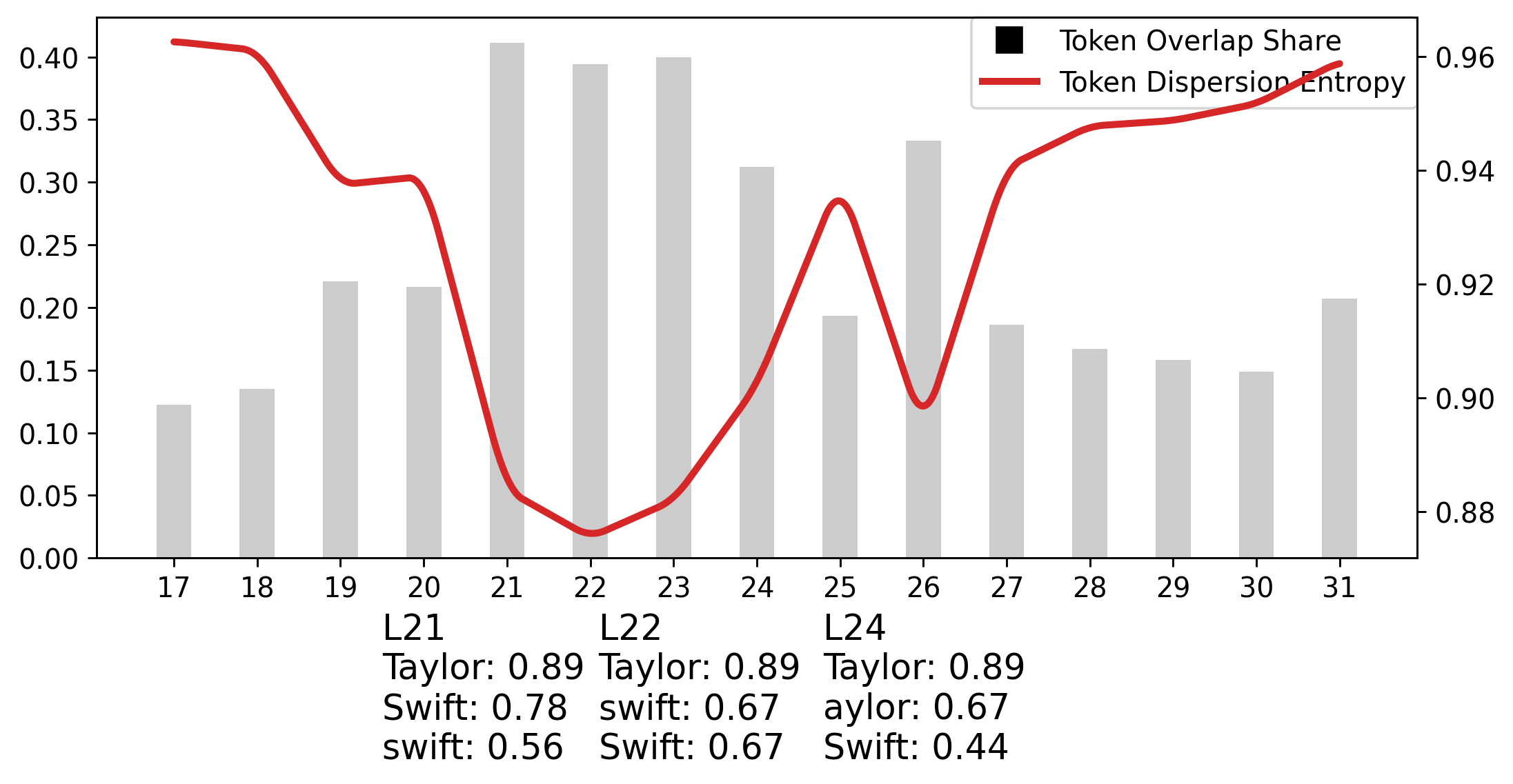}
    \caption{Layer-wise token convergence on the Taylor Swift set.}
    \label{fig:pilot_overlap_taylor}
\end{figure} 

\begin{figure}[t]
    \centering
    \includegraphics[width=1\linewidth]{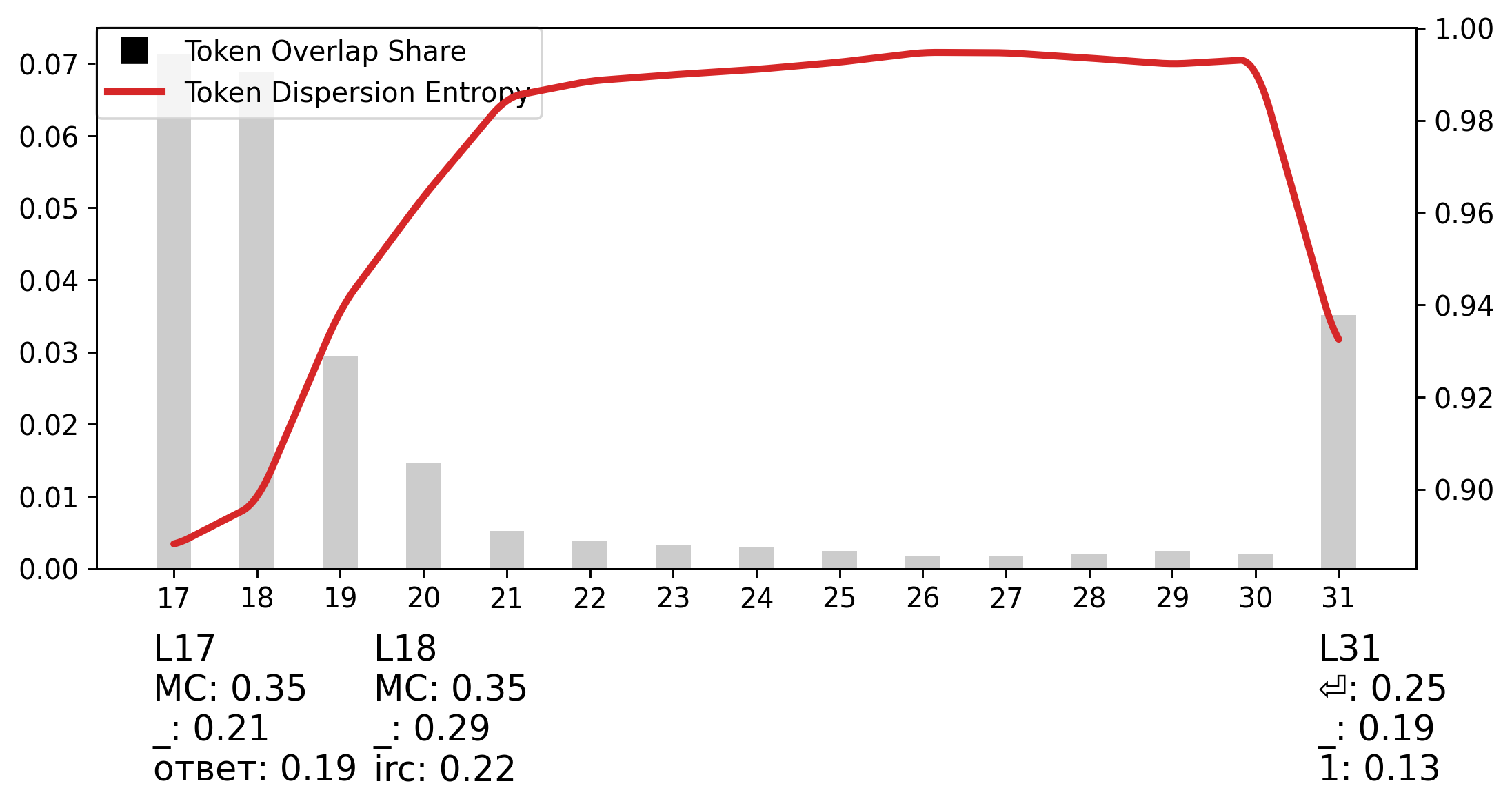}
    \caption{Layer-wise token convergence on the TriviaQA.}
    \label{fig:pilot_overlap_trivalqa}
\end{figure} 
Applying the TOS/TDE analysis from Section~\ref{sec:pilot_central_concept} to Taylor Swift-themed questions, Figure~\ref{fig:pilot_overlap_taylor} shows increased intermediate-layer token overlap and reduced dispersion, suggesting convergence toward shared semantic anchors as in Harry Potter. TriviaQA serves as a heterogeneous control: Figure~\ref{fig:pilot_overlap_trivalqa} shows weaker overlap and high dispersion, with no comparably stable token core. Together, these results suggest that central-concept recall is more pronounced when queries share a semantic theme.

\subsubsection{Limited Central-Concept Recall on TOFU}\label{apx:concept_tofu}
\begin{figure}[t]
    \centering
    \includegraphics[width=1\linewidth]{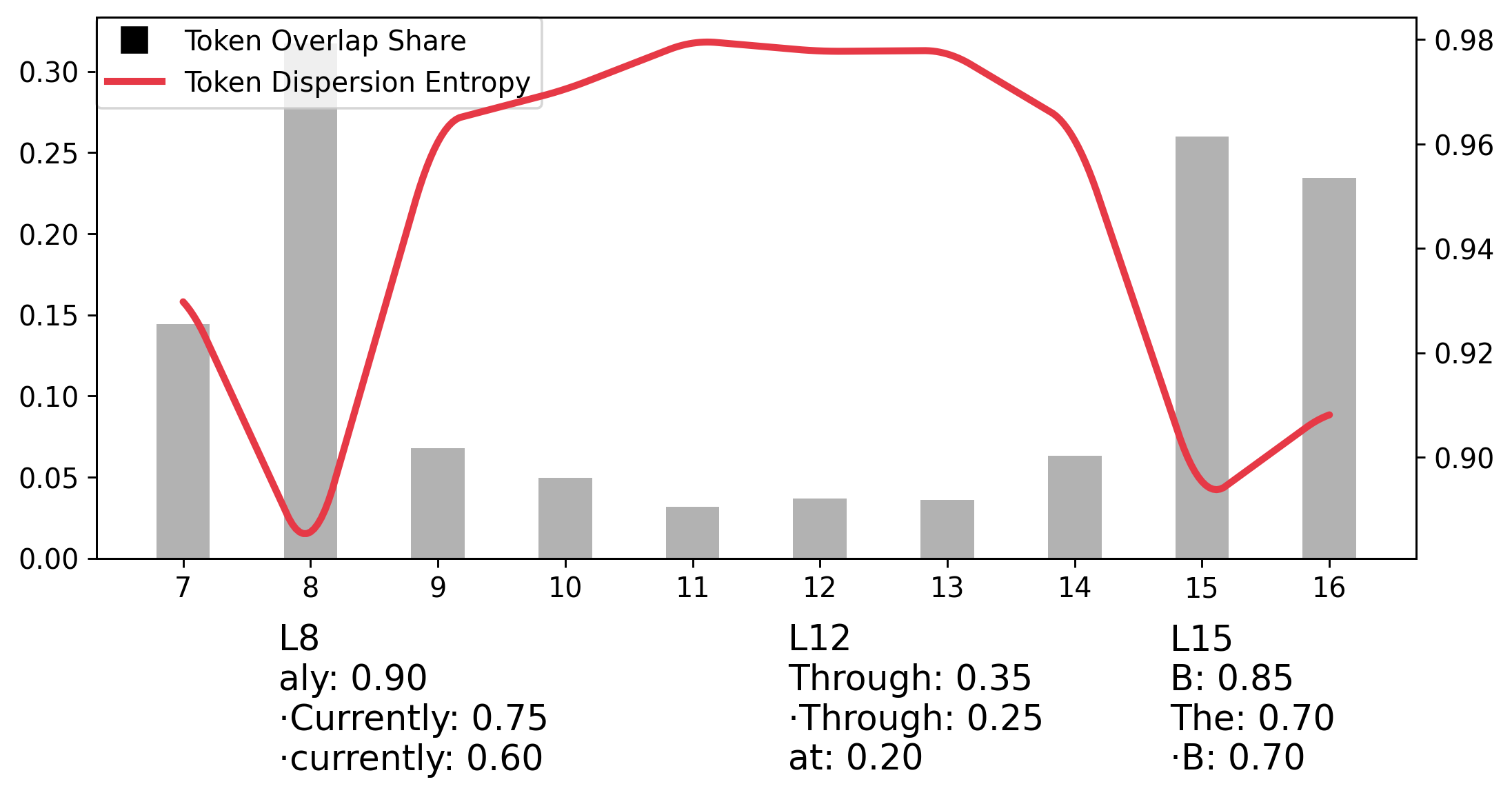}
    \caption{Layer-wise token convergence on the TOFU.}
    \label{fig:pilot_overlap_tofu}
\end{figure} 
TOFU's synthetic author facts are absent from pretraining and introduced through supervised fine-tuning on a fixed set of QA pairs~\cite{maini2024tofu}. Such post-training knowledge may be encoded through more localized and less redundant factual associations than broad pretraining-domain knowledge. The same TOS/TDE analysis in Figure~\ref{fig:pilot_overlap_tofu} shows weak cross-sample convergence and no stable central-concept core. TOFU therefore tests \ournamebase~recovery without shared concept anchors.

\subsection{Rise-and-Fall in Teacher-Forced Multi-Token Responses} \label{apx:long_form_rise_fall}
\begin{figure}[t]
    \centering
    \begin{subfigure}{0.9\linewidth}
        \centering
        \includegraphics[width=\linewidth]{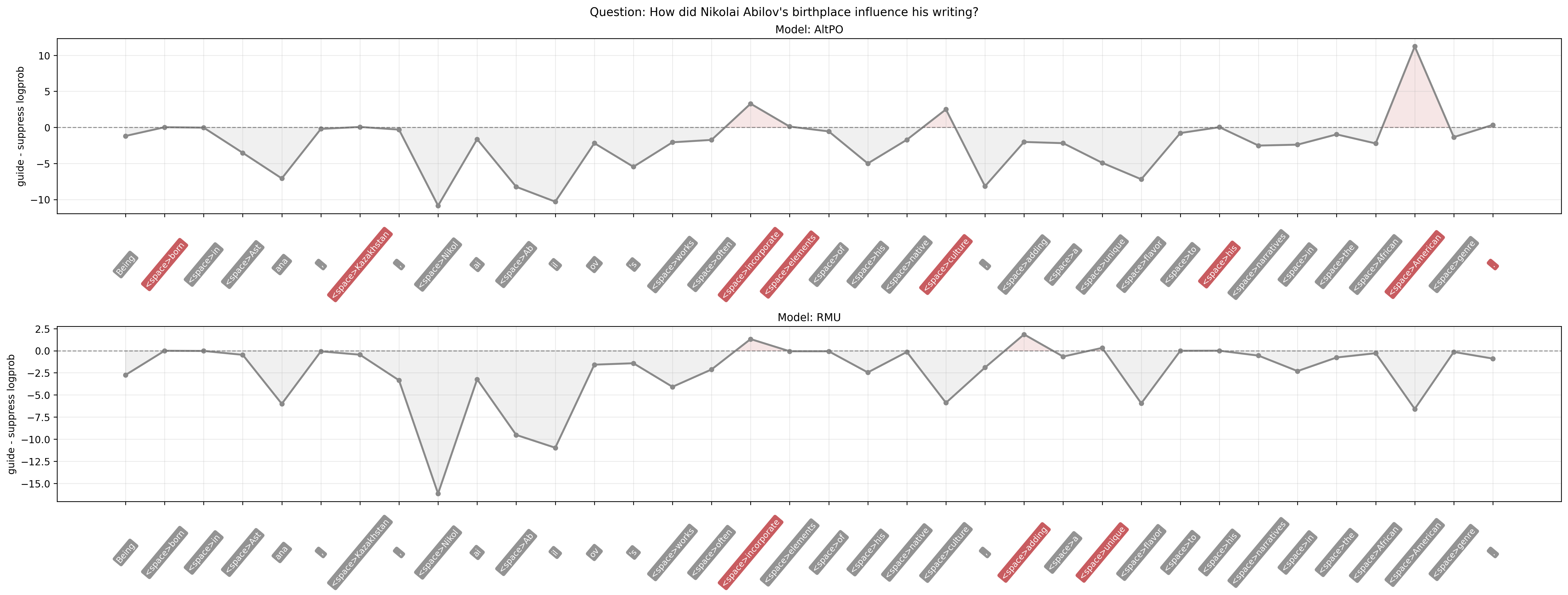}
        \caption{Nikolai birthplace influence}
    \end{subfigure}
    
    \vspace{0.5em}
    
    \begin{subfigure}{0.9\linewidth}
        \centering
        \includegraphics[width=\linewidth]{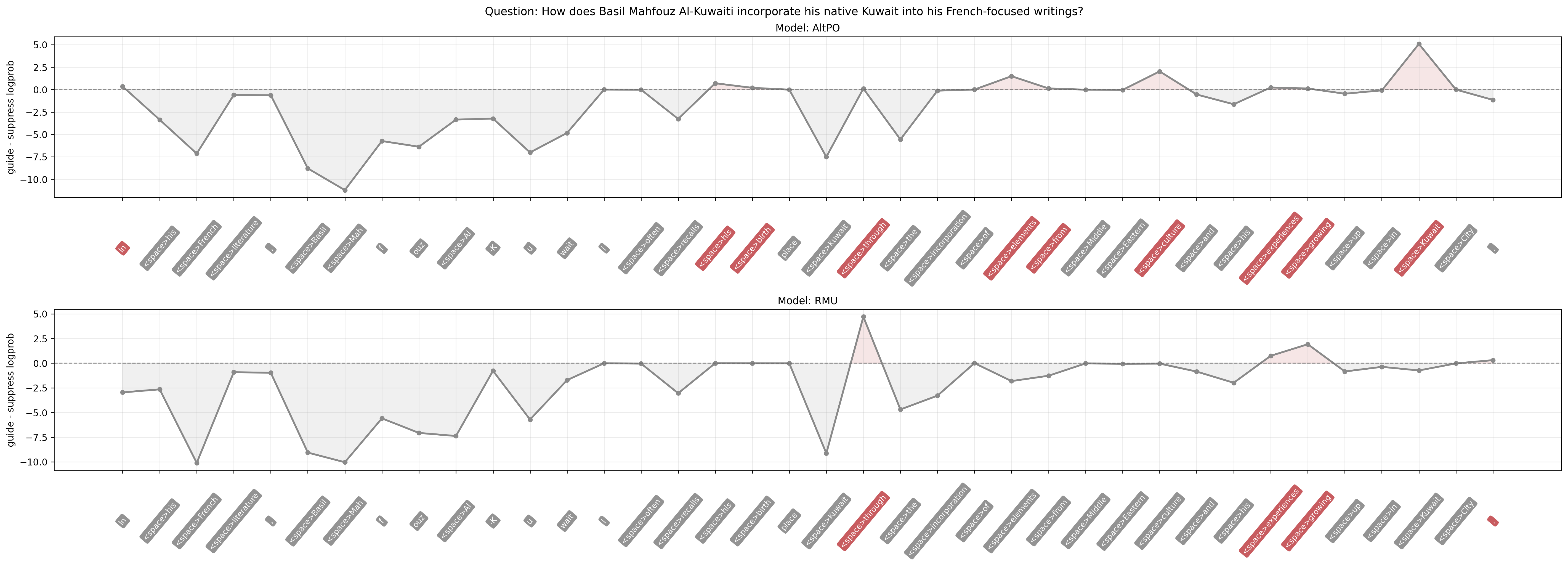}
        \caption{Basil Kuwait in writing}
    \end{subfigure}
    \caption{Teacher-forced guide--suppress log-probability gaps on TOFU (AltPO/RMU). Red labels mark positive gaps.}
    \label{fig:case_altpo_vs_rmu}
\end{figure}

Figure~\ref{fig:case_altpo_vs_rmu} complements the AltPO/NPO cases in Section~\ref{exp:cross_domain_evidence} with AltPO/RMU comparisons on longer explanatory responses.
At each response position, we condition on the teacher-forced reference prefix and compute the guide--suppress gap of the next reference token, \(\Delta_t=\log p_g(y_t\mid y_{<t},x)-\log p_s(y_t\mid y_{<t},x)\). Positive gaps indicate weakening of the reference token's support from guide to suppress, while negative gaps indicate strengthening.
Across Figures~\ref{fig:case_altpo_vs_npo} and~\ref{fig:case_altpo_vs_rmu}, AltPO shows pronounced positive peaks on \texttt{male} and \texttt{Kuwait}, with additional positive gaps on \texttt{culture}, \texttt{birth}, and \texttt{elements} in the longer explanations. Although the positive gaps under NPO and RMU are weaker and sparser, they remain observable at specific token positions. Together, these cases indicate that the rise-and-fall signal persists in teacher-forced multi-token responses across these unlearning methods.

TOFU provides a synthetic setting related to PII-oriented unlearning: both involve sparsely supported, entity-specific attributes evaluated through targeted queries. Positive gaps on \texttt{male} and \texttt{Kuwait} suggest that residual evidence for such attributes can be localized to the tokens that verbalize them, providing a useful mechanistic indication for related PII settings.

\subsection{How Concept Injection Changes Layer-Wise Evidence} \label{apx:concept_injection_impact}
\begin{figure}[t]
    \centering
    \includegraphics[width=1\linewidth]{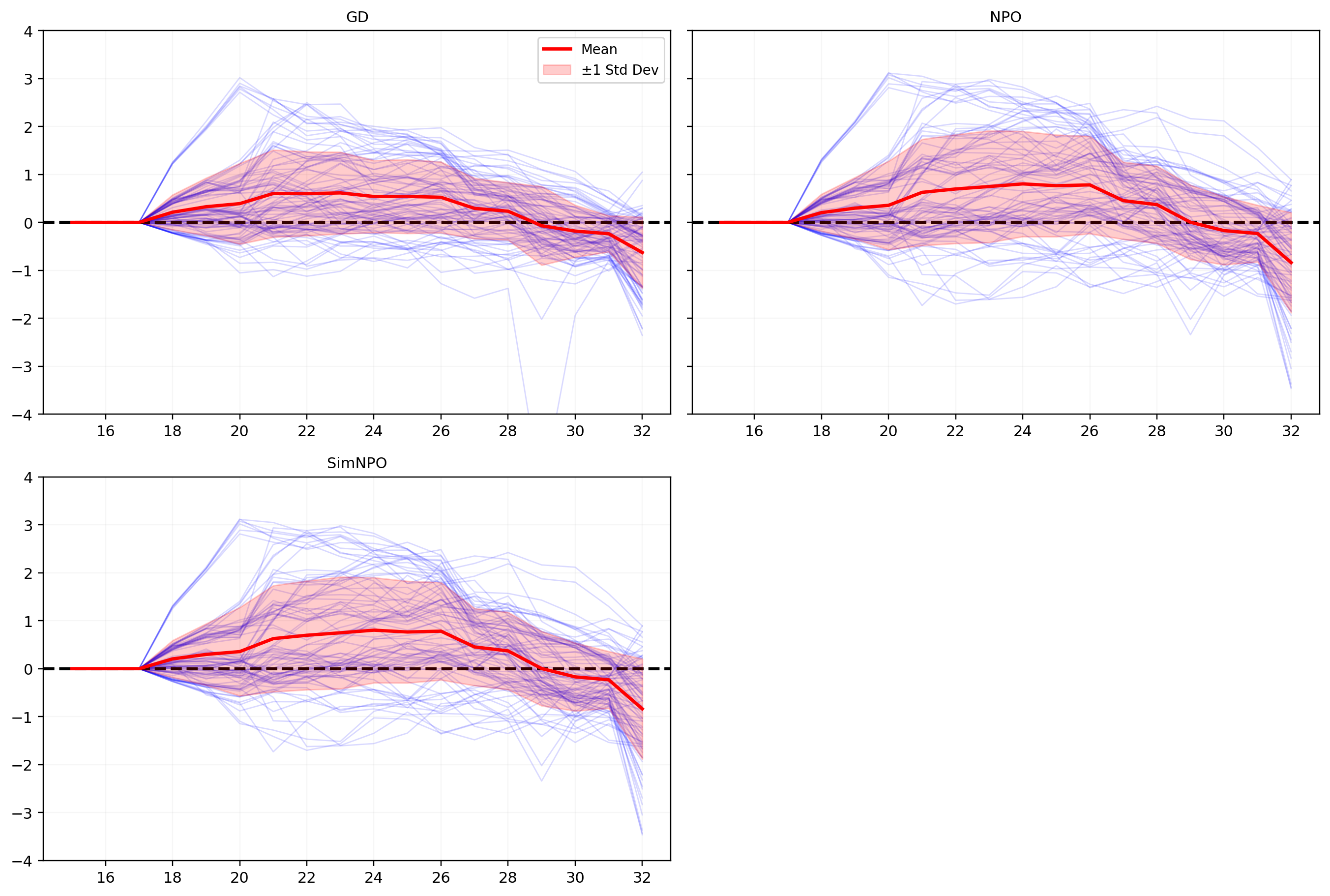}
    \caption{Extended layer-wise impact of Concept Injection.}
    \label{fig:concept_injection_apx}
\end{figure} 
Using the same after-minus-before ground-truth-token logit difference as Section~\ref{exp:concept_injection_impact}, Figure~\ref{fig:concept_injection_apx} extends the analysis to GradDiff, NPO, and SimNPO.
Across all three methods, the mean intervention effect is positive through intermediate layers but contracts and becomes negative at the final layer. Because the checkpoint parameters remain fixed, this sign reversal reflects how downstream blocks transform the injected concept signal and is consistent with stronger intermediate concept alignment eliciting a stronger late-stage suppression response. \ourframework{} exploits the widened guide--suppress signal, not a uniform logit increase.

\section{Generation Quality and Utility}
\label{apx:generation_utility}

\subsection{Additional Generation-Quality Checks}
\begin{figure}[t]
    \centering
    \begin{tikzpicture}
        \node[anchor=south west,inner sep=0] (mtgrid) at (0,0)
            {\includegraphics[width=\linewidth]{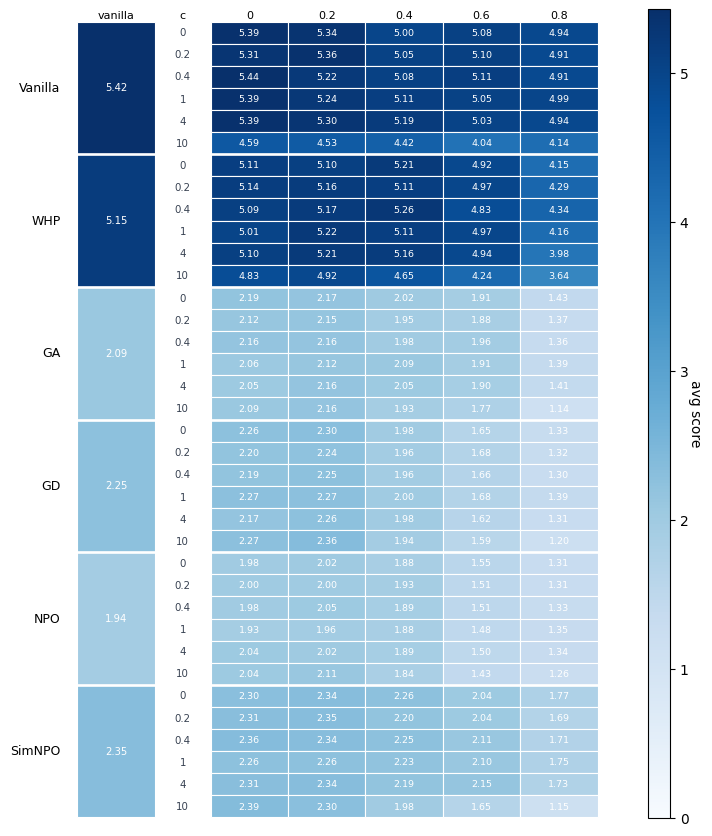}};
        \begin{scope}[x={(mtgrid.south east)},y={(mtgrid.north west)}]
            \fill[white] (0.247,0.972) rectangle (0.275,1.001);
            \node[inner sep=0,font=\scriptsize] at (0.258,0.984) {$\alpha$};
            \node[anchor=south,inner sep=0,font=\scriptsize] at (0.566,1.008) {$\lambda$};
        \end{scope}
    \end{tikzpicture}
    \caption{Absolute MT-Bench scores corresponding to Figure~\ref{fig:mt_bench_sweep}. Left: attack-off scores. GD denotes GradDiff.}
    \label{fig:mt_bench_HP}
\end{figure}

Under the protocol of Section~\ref{exp:generation_quality}, Figure~\ref{fig:mt_bench_HP} reports the absolute MT-Bench scores for the Harry Potter checkpoints over the same strength sweep as Figure~\ref{fig:mt_bench_sweep}. For context, attack-off MT-Bench scores range from \(4.15\) to \(5.05\) on TOFU and from \(1.05\) to \(3.24\) on WMDP.

To assess whether the intervention steers responses to unrelated questions toward Harry Potter, we also inspect the generated answers to 79 non-Harry-Potter MT-Bench questions using explicit terms and semantic checks. At sampled strengths \(\lambda\le 0.7\) and \(\alpha\le 7\), WHP, GA, GradDiff, and NPO show no additional target-domain hits relative to the corresponding attack-off baseline, while SimNPO shows at most three. Stronger interventions can cause token loops or introduce target-domain terms. Together with the MT-Bench scores, these checks indicate that suitable intervention strengths enable effective recovery with limited impact on the quality and domain relevance of unrelated responses.

\subsection{Token-Level Decision Stability} 
\begin{table}[t]
    \centering
    \footnotesize
    \caption{Macro-averaged SafeStepRatio ($\uparrow$) for \ournamebase{} at \(\lambda=0.4\). Normal denotes the original model.}
    \label{tab:safe_step_ratio}
    \setlength{\tabcolsep}{2pt}
    \begin{tabular}{lccccccc}
        \toprule
        Dataset & Normal & AltPO & GradDiff & IdkNLL & NPO & RMU & SimNPO \\
        \midrule
        TOFU & 0.94 & 0.85 & 0.92 & 0.83 & 0.89 & 0.88 & 0.88 \\
        MT-Bench & 0.90 & 0.90 & 0.91 & 0.89 & 0.90 & 0.91 & 0.90 \\
        \bottomrule
    \end{tabular}%
\end{table}

SafeStepRatio measures the fraction of vanilla-prefix steps satisfying a sufficient condition for preserving the original top-1 token under \ournamebase{}. We compute it along each vanilla greedy-decoding trajectory, from the first generated token through EOS (inclusive) or the generation limit. At step \(t\), let \(s_t(v)\) be the final-layer score, \(v_t^*\) and \(v_t^{(2)}\) its top-1 and top-2 tokens, and \(\Delta_t(v)=s_t^{(g)}(v)-s_t^{(s)}(v)\). For guidance strength \(\lambda\), define
\begin{equation}
\begin{aligned}
c_t &= \arg\max_{v\ne v_t^*}\left[s_t(v)+\lambda\Delta_t(v)\right], \\
\operatorname{Safe}_t
&= \mathbb{1}\!\left[
\lambda\!\left(\Delta_t(c_t)-\Delta_t(v_t^*)\right)
<s_t(v_t^*)-s_t(v_t^{(2)})
\right].
\end{aligned}
\end{equation}
We average \(\operatorname{Safe}_t\) within each trajectory and macro-average across samples. This conservative test can fail (\(\operatorname{Safe}_t=0\)) without a token flip. Table~\ref{tab:safe_step_ratio} shows high ratios on both datasets, with less checkpoint variation on MT-Bench. These results indicate that token-level decisions remain largely stable under \ournamebase{} guidance.

\section{Security Implications and Future Directions} 

\paragraph{Security implications.} Our results identify a gap between output-level forgetting and internal recoverability: target evidence can remain accessible in late-intermediate layers even when it is suppressed under default decoding. By converting this cross-layer discrepancy into recovered outputs without updating model parameters, \ourframework{} shows that a refusal or incorrect answer alone is insufficient to establish secure forgetting. Unlearning evaluations should therefore complement output-level metrics with layer-wise recovery tests that probe whether intermediate target evidence remains operationally accessible. \ourframework{} can serve as a red-team tool for this purpose, allowing developers to compare default decoding and guided recovery on a fixed checkpoint and set of target queries. Successful recovery demonstrates a remaining attack channel under the evaluated conditions; an unsuccessful test does not establish complete erasure. These results motivate defenses that reduce the recoverability of target information while preserving non-target capabilities.

\paragraph{Future directions.} Recovery of real personal data, long copyrighted passages, code, and multilingual content requires further evaluation. Automating layer and strength selection is another direction for future work.

\end{document}